\documentclass[aip,jcp,reprint,amsmath,amssymb,nofootinbib,floatfix]{revtex4-2}

\usepackage{graphicx}
\usepackage{bm}
\usepackage{dcolumn}
\usepackage{booktabs}
\usepackage[hidelinks]{hyperref}

\newcommand{\E}{\mathbb{E}}
\newcommand{\Var}{\operatorname{Var}}
\newcommand{\CV}{\mathrm{CV}}
\newcommand{\Gw}{G_{w}}
\newcommand{\Nw}{N_{w}}
\newcommand{\finf}{f_{\infty}}

\DeclareUnicodeCharacter{200B}{}
\DeclareUnicodeCharacter{00A0}{~}
\newcommand{\pc}[2]{\parbox[t]{#1}{\raggedright\strut#2\strut}}

\begin{document}

\title{Gain-weighted sampling and compositional bias in surface-enhanced Raman spectra: A two-level compound-sum theory}

\author{Joel F\'elix Silva Diniz Filho}
\email{joel.felix@ufma.br}
\affiliation{Coordination of the Licentiate Degree Program in Natural Sciences - Physics, CCBA, Federal University of Maranh\~ao, Bacabal, Maranh\~ao 65700-000, Brazil}

\date{\today}

\begin{abstract}
The average of many surface-enhanced Raman scattering (SERS) spectra is routinely read as the spectrum of the sample. We develop a statistical theory of this average from a two-level compound Poisson model of aggregates and adsorption sites with gain-dependent competitive occupancy. The mean spectrum converges to a gain-weighted composition, set by the overlap between the sites each species can enter and the upper tail of the enhancement distribution, not to the molecular composition. Calibration removes the difference only when standard and sample share accessibility, coverage and substrate region. Among the estimators examined, only the ratio of means converges to this target; per-spectrum normalization creates biases that more spectra do not remove. The site-tail contribution to precision is governed by the molecule-equivalent count $\Nw=C_{\mathrm{tot}}/\hat s_w$, divided by a variance factor when sites are correlated. These results hold for any gain law, but the numbers attached to them do not. For the enhancement distribution measured by Fang, Seong and Dlott, the convergence thresholds rest largely on the extrapolated tail above the damage threshold and move by orders of magnitude between gain laws, whereas the apparent fraction of a species excluded from the hottest sites changes little within that law. A geometric model of gap exclusion yields the accessibility function and its sharpness. Public interlaboratory data test only part of the predictions and disagree with the model in two respects. An isotopologue experiment based on the exact identity $\Var(f)=p(1-p)\E[Q]$ can test the tail statistics.
\end{abstract}

\maketitle

\section{Introduction}
\label{sec:intro}

Quantitative SERS rests on an assumption that is rarely stated: that the mean of many spectra recorded from a sample represents its molecular composition.\cite{Xu2025,Fornasaro2020} The assumption is reasonable when every molecule contributes a comparable signal. In SERS it does not. The enhancement factor varies over many decades between adsorption sites, and the signal of a measurement is dominated by the rare sites with the highest gain. Le Ru, Etchegoin and Meyer showed that the enhancement around a single hot spot follows a long-tailed distribution, that the summed signal of several hundred molecules remains skewed, and that apparent Poisson statistics of single-molecule intensities can arise from limited sampling of such a distribution.\cite{LeRu2006JCP,Etchegoin2007PCCP} They also identified the intensity-weighted mean $\langle F^2\rangle/\langle F\rangle$ as the effective enhancement for vibrational pumping and estimated from the central limit theorem that $100(\sigma_F/\langle F\rangle)^2$ molecules are needed for 10\% fluctuations.\cite{LeRu2006JCP} Fang, Seong and Dlott measured the site-enhancement distribution of a silver film-over-nanosphere (AgFON) substrate and found that 63 sites in $10^6$ produce 24\% of the signal.\cite{Fang2008} Phenomenological and multiscale descriptions of the distribution followed.\cite{LeRu2009,Zito2016} With two analytes, the fraction of each one in a spectrum identifies single-molecule events,\cite{LeRu2006JPCB,Etchegoin2007AC,Dieringer2007} and isotopologues serve as internal standards for quantification.\cite{Zhang2005}

These studies established that SERS intensities converge slowly. They did not address what the average converges to when a sample contains more than one species, or which estimator reaches that target. Two features of practical SERS make the question pressing. First, the hottest sites are narrow gaps, which small molecules enter and large ones may not,\cite{Yang2024} and even an isotopologue pair binds competitively to sites inside and outside nanogaps, so that its peak intensities are not linear in the mixing ratio.\cite{Grys2021} Samples of proteins, viral particles or serum components are then sampled with species-dependent weights.\cite{Gobbato2025,Ye2022,Liu2025} Second, spectra are usually normalized one by one (by area, by vector norm or by a reference band) before averaging. Normalization changes the estimator, and with heavy-tailed weights the choice of estimator decides which composition is measured. Gain weighting affects accuracy only when calibration and sample differ in accessibility; when reference spectra are recorded on the same substrate, at the same coverage and for analytes of the same accessibility, it is absorbed in a relative sensitivity factor. We keep the two cases apart throughout.

This paper develops a statistical theory of how a spectroscopic measurement samples a heterogeneous surface, and applies it to both questions. The physical ingredients are three: the enhancement varies over many decades between sites, molecules occupy those sites competitively and with species-dependent access, and each spectrum sums a finite, random set of occupied sites. Section~\ref{sec:model} writes the spectrum as a compound Poisson sum on two levels with gain-dependent competitive occupancy, which separates five compositions that are usually treated as one; it derives the accessibility function from a geometric model of gap exclusion and adds a minimal model of site renewal during acquisition. Section~\ref{sec:fang} gives the moments of the Fang distribution in closed form and identifies its characteristic gain scale. Section~\ref{sec:convergence} computes the exact expected weight concentration $\E[Q_n]$, shows that the soft cutoff widens the crossover to finite-variance behavior by three and a half decades, and tests how much of this depends on the gain law and on spatial correlation between sites. Section~\ref{sec:criterion} turns these results into a representativeness criterion that does not rely on the variance between replicates. Section~\ref{sec:estimators} gives the targets and biases of the common compositional estimators and the conditions under which calibration removes them, and Sec.~\ref{sec:digital} compares digital counting with analog averaging. Section~\ref{sec:ils} sorts the predictions into those the public interlaboratory data are compatible with, those they cannot test and those they contradict, and Sec.~\ref{sec:identifiability} states what spectra can and cannot identify and proposes an isotopologue experiment that tests the tail statistics, with its simulated power. Results are of three kinds, kept apart throughout and listed in Table~\ref{tab:status}: identities that hold for any gain law, numbers conditional on the Fang law, and numbers that rest on its extrapolated tail. No public data set we found reaches the regime of the tail predictions, which are therefore presented as predictions.

\section{Two-level compound-sum model}
\label{sec:model}

\subsection{Signal equation}

A spectrum $i$ records the Raman signal from $K_i$ aggregates (or hot-spot regions) in the focal volume. Aggregate $j$ carries a gain factor $A_j$ with $\E[A]=1$ and holds sites $s=1,\dots,m$ with site gains $g_{js}$ drawn from a law $p(g)$. Site $s$ is occupied by species $c$ with indicator $n_{js,c}\in\{0,1\}$. The intensity in band $k$ is
\begin{equation}
S_{i,k}=F_i\sum_{j=1}^{K_i}A_j\sum_{s=1}^{m}g_{js}\,\rho_{js,k}\sum_{c}n_{js,c}\,\sigma_{k,c}\,\omega_{js,c}+b_{i,k}+\varepsilon_{i,k},
\label{eq:signal}
\end{equation}
where $\sigma_{k,c}$ is the Raman cross section, $\omega$ an orientation factor with unit mean, $\rho_{js,k}$ the band dependence of the gain ($\rho\equiv1$ in the $|E|^4$ approximation\cite{LeRu2006CPL}), $F_i$ a common factor from focus, position, batch and laboratory, $b$ a background and $\varepsilon$ detection noise. We take $K_i\sim\mathrm{Poisson}(\kappa)$ for dilute random deposition, sites independent given the aggregate, and competitive Langmuir occupancy with a gain-dependent accessibility,
\begin{equation}
\theta_c(g)=\frac{K_cx_c\,a_c(g)}{1+\sum_{c'}K_{c'}x_{c'}\,a_{c'}(g)},\qquad a_c(g)=\frac{1}{1+(g/G_c)^{\nu}}.
\label{eq:occupancy}
\end{equation}
Here $x_c$ is the mole fraction, $K_c$ an affinity constant and $G_c$ the gain above which species $c$ no longer fits into a site, with sharpness $\nu$. The accessibility encodes the observation that the hottest sites are gaps that exclude large analytes.\cite{Yang2024} The limit $a_c\equiv1$ recovers occupancy independent of gain. Table~\ref{tab:symbols} collects the symbols.

The logistic form follows from a simple geometric model. Let a site in a gap of width $a$ have gain $g=h_0a^{-2p}e^{\epsilon}$, where $|E|^2\propto a^{-p}$ at the gap center\cite{McMahon2011} and $\epsilon$, with standard deviation $\sigma$, collects the dependence on position in the gap, curvature and orientation. A molecule of size $d$ enters only gaps with $a\ge d$. If gap widths are spread uniformly in $\ln a$ over the relevant range and $\epsilon$ is Gaussian, a site of gain $g$ is accessible with probability $\Phi[(\ln G_c-\ln g)/\sigma]$, with $G_c=h_0d^{-2p}$ and $\Phi$ the standard normal distribution function. The logistic of Eq.~\eqref{eq:occupancy} with $\nu=1.702/\sigma$ reproduces this probit to within 0.01 at every gain, and the apparent fractions of Sec.~\ref{sec:estimators} to within $10^{-3}$ (Table~S20). The sharpness thus measures the spread of gains among sites of one gap width ($\sigma=0.5$ to 2 gives $\nu=3.4$ to 0.85), and $G_c$ the molecular size through the gap scaling. Both remain model parameters: neither the log-uniform spread of widths nor $\sigma$ comes from an electromagnetic calculation for a specific substrate.

\begin{table}
\caption{Principal symbols.}
\label{tab:symbols}
\begin{ruledtabular}
\begin{tabular}{ll}
\pc{0.34\columnwidth}{Symbol} & \pc{0.6\columnwidth}{Meaning}\\
\hline
\pc{0.34\columnwidth}{$g$, $\eta$, $p(g)$} & \pc{0.6\columnwidth}{site gain (enhancement factor) and its law}\\
\pc{0.34\columnwidth}{$A_j$, $\kappa$, $\CV_A$} & \pc{0.6\columnwidth}{aggregate factor, aggregates per spectrum, its dispersion}\\
\pc{0.34\columnwidth}{$F$} & \pc{0.6\columnwidth}{common factor (focus, position, batch)}\\
\pc{0.34\columnwidth}{$a_c(g)$, $G_c$, $\nu$} & \pc{0.6\columnwidth}{accessibility of species $c$, exclusion gain, sharpness}\\
\pc{0.34\columnwidth}{$x_c$, $\phi^{\mathrm{ads}}_c$, $\phi^{G}_c$} & \pc{0.6\columnwidth}{molecular, adsorbed and gain-weighted compositions}\\
\pc{0.34\columnwidth}{$f$, $\finf$} & \pc{0.6\columnwidth}{fraction of B in one spectrum; gain-weighted fraction}\\
\pc{0.34\columnwidth}{$R(G_c)$} & \pc{0.6\columnwidth}{share of the intensity generated below $G_c$}\\
\pc{0.34\columnwidth}{$\eta_c=A'^4$, $\eta_{\min}$} & \pc{0.6\columnwidth}{characteristic gain scale; lower end of the law}\\
\pc{0.34\columnwidth}{$1+\CV^2$} & \pc{0.6\columnwidth}{$\E[g^2]/\E[g]^2$ per site}\\
\pc{0.34\columnwidth}{$\Gw$, $G_3$} & \pc{0.6\columnwidth}{$\E[g^2]/\E[g]$ and $\E[g^3]/\E[g^2]$}\\
\pc{0.34\columnwidth}{$Q_n$} & \pc{0.6\columnwidth}{$\sum g_i^2/(\sum g_i)^2$ over $n$ contributions}\\
\pc{0.34\columnwidth}{$\psi_n$, $D_n$} & \pc{0.6\columnwidth}{$n\E[Q_n]/(1+\CV^2)$ and $\E[Q_n]/(1-\alpha)$}\\
\pc{0.34\columnwidth}{$\Nw$, $n_w$} & \pc{0.6\columnwidth}{molecule equivalents, $C_{\mathrm{tot}}/\hat s_w$; per spectrum}\\
\pc{0.34\columnwidth}{$\chi$} & \pc{0.6\columnwidth}{variance factor of correlated sites}\\
\end{tabular}
\end{ruledtabular}
\end{table}

\subsection{Five compositions}

For two or more species the model separates five quantities: (i) the original composition $x_c$; (ii) the available composition, $x_c$ weighted by transport to the surface; (iii) the adsorbed composition $\phi^{\mathrm{ads}}_c\propto\int\theta_c(g)p(g)\,dg$; (iv) the gain-weighted composition
\begin{equation}
\phi^{G}_c=\frac{\int g\,\theta_c(g)\,p(g)\,dg}{\sum_{c'}\int g\,\theta_{c'}(g)\,p(g)\,dg};
\label{eq:phiG}
\end{equation}
and (v) the estimated composition, which depends on the estimator and on the calibration. If reference spectra were recorded from pure samples, they carry the gain weighting of the pure condition, and the correction does not cancel when accessibility changes in the mixture. The results below show that the mean spectrum targets (iv), that common estimators target neither (iii) nor (iv), and that (iv) itself depends on coverage.

\subsection{Moments of a spectrum}

For one species and $\rho\equiv1$, let $I=\E[S]$ be the mean intensity in units of the unenhanced Raman signal of one molecule. Applying the compound Poisson identities on both levels (Appendix~\ref{app:prop1}) gives
\begin{equation}
\frac{\Var(S)}{I^{2}}=\frac{1+\CV_A^{2}}{\kappa}+\frac{G^{\mathrm{tot}}_{w}}{I},\qquad G^{\mathrm{tot}}_{w}=\frac{\E[A^2g^{2}]}{\E[Ag]}.
\label{eq:cv2}
\end{equation}
The first term is an aggregate floor, set by the number of independent aggregates; the second is the site-tail term, set by the intensity-weighted mean of the product $Ag$. For $A$ independent of $g$, $G^{\mathrm{tot}}_w=(1+\CV_A^2)\Gw$ with $\Gw=\E[g^2]/\E[g]$. A measurement of the site distribution over a whole substrate samples the product $Ag$, and its intensity-weighted mean is $G^{\mathrm{tot}}_w$. Fang's distribution is of this kind, although it is an ensemble measurement rather than a single-molecule one (Sec.~\ref{sec:fang}). In what follows we therefore use the Fang law as the law of $Ag$ and write $\Gw$ for its intensity-weighted mean; the floor is the only additional parameter, and the aggregate factor must not be applied a second time. A common factor adds $\CV_F^{2}$ multiplicatively, and clustering of aggregates (negative binomial $K$ with parameter $r$) adds a floor $1/r$ that does not decrease with focal area.

Eq.~\eqref{eq:cv2} gives Taylor's law $\Var(S)=(1+\CV_A^2)I^2/\kappa+G^{\mathrm{tot}}_w I$, whose exponent moves from 1 to 2 at $I^*=\kappa G^{\mathrm{tot}}_w/(1+\CV_A^2)$. Shot noise adds a term proportional to $I$ of the same form, so a fit of the $1/I$ slope measures $G^{\mathrm{tot}}_w$ plus the detector gain. Because $\kappa$ and $I$ both scale with focal area, varying the area alone cannot separate the two terms; the concentration must be varied at fixed area.

\subsection{Covariance between bands}

With $C$ species and $\rho\equiv1$ the signal covariance is $\kappa\E[A^2]\,\mathbf{W}\,\E[\mathbf{U}\mathbf{U}^{\mathsf T}]\,\mathbf{W}^{\mathsf T}$, with $W_{kc}=\sigma_{k,c}$ and $U_c=\sum_s g_sn_{s,c}$. Its rank is at most $C$; the common factor $F$ adds a rank-one term along the mean spectrum, and a band-dependent gain adds rank. A consequence is that a mixture of fixed composition shows a second principal component even when all spectra come from the same homogeneous sample. Its population share is set by the contrast between the reference spectra and by the gain law, not by heterogeneity (Table~S23). For two species with references of cosine 0.5, Fang gains and 1\% noise it is 0.25; it rises to 0.45 at cosine 0.1 and falls to 0.05 at 0.9, and it hardly changes with the number of bands (12 to 200) or of molecules per spectrum ($10^2$ to $10^4$). With light-tailed gains (exponential, $\CV=1$) the aggregate floor dominates and PC2 carries 0.013. Three species give two such components (0.31 and 0.11). PC2 points along the difference of the references (median cosine 0.94). With heavy-tailed gains its share in a finite data set is itself widely dispersed: over 40 replicate data sets of 1000 spectra the median was 0.17, with 10th and 90th percentiles of 0.03 and 0.24, and with 5000 spectra 0.06 and 0.25. A PC2 of this size measures the spectrum-to-spectrum fluctuation of the sampled composition, and a change of its share between data sets of one sample is not evidence of heterogeneity.

\subsection{Site renewal during acquisition}
\label{sec:renewal}

The model treats sites as static during an acquisition. In colloids, and on solid substrates under prolonged illumination, molecules diffuse, desorb, readsorb and photodegrade, so that one molecule may sample several sites within the integration time $T$. In the simplest renewal model a molecule visits $K=T/\tau_s$ independent sites, $\tau_s$ being the residence time, and its weight is the mean $h=K^{-1}\sum_{k=1}^{K}g_k$. Then $1+\CV_h^2=1+\CV^2/K$, the Laplace transform of $h$ is $\phi_g(t/K)^K$, and $\E[Q_n]$ follows from Eq.~\eqref{eq:EQn} with that transform (Appendix~\ref{app:numerics}); a Monte Carlo check at $K=10$ agrees within two standard errors. Renewal shortens the crossover in number of molecules by about the factor $K$ but leaves the threshold $\psi=0.9$ in $N_{w,h}=n/(1+\CV_h^2)$ between 786 and 814 up to $K=10^2$, because a single-molecule calibration recorded under the same acquisition conditions already contains the averaging; the threshold falls to 584 at $K=10^3$ and 80 at $K=10^4$, where $h$ becomes narrow [Fig.~\ref{fig:robust}(b)]. Renewal does not remove exclusion: a molecule that cannot enter the gaps averages only over accessible sites, and $R(G_c)$ of Sec.~\ref{sec:estimators} is unchanged. Photodegradation of the hottest sites truncates the tail, which in this description lowers $\eta_c$. The static picture applies when $T\ll\tau_s$, as for molecules chemisorbed on a solid substrate; for colloids in solution $K$ has to be estimated, for instance from the decorrelation time of single-molecule intensity fluctuations. The renewal model is minimal, with independent and equivalent visits, and does not describe the molecular dynamics of a real substrate. A distribution of residence times, hops correlated between neighboring sites, or adsorption that depends on the previous site would replace $K$ by an effective number of independent visits smaller than $T/\tau_s$, which the same decorrelation measurement would estimate.

\section{Statistics of the measured enhancement distribution}
\label{sec:fang}

Fang \textit{et al.}\ measured the distribution for benzenethiolate on a silver film over 330~nm nanospheres at 532~nm by an ensemble method: laser pulses of increasing field burned away molecules at sites of progressively lower enhancement, and the distribution was inferred from the loss of signal after each pulse.\cite{Fang2008} The inversion assumes that the damage threshold of a molecule is set by its local field, so the shape of the law, and above all its top, is a model inference rather than a direct count. They described their data with $p(\eta)\propto\eta^{-1.75}\exp(-\eta^{1/4}/A')$ for $\eta\ge\eta_{\min}=2.8\times10^4$. We fitted $A'$ to the 14 tabulated percentages of molecules and intensity per decade, using the closed-form decade fractions below, and obtained $A'=119.07$; a bootstrap over the rounding of the table gives 115.7 to 122.2 (95\%). The two columns of the table, fitted separately, give 114.9 and 122.5. The fitted law reproduces the molecule percentage of every decade to within 8\%, and the intensity percentage to within 5\% except above $10^{10}$, where it exceeds the table by 12\% (Table~S15). The tabulated percentages derive from the distribution that Fang \textit{et al.}\ inferred from their measurements, so the fit recovers their parameter rather than testing the functional form, and the interval above reflects rounding only. The absolute calibration of the gain ($\pm44\%$ in the original work) dominates every absolute number below and is carried as such.

\textbf{Lemma 1} (moments). For $p(\eta)\propto\eta^{-1-\alpha}\exp[-(\eta/\eta_c)^{\zeta}]$ on $\eta\ge\eta_{\min}$,
\begin{equation}
\E[\eta^{q}]=\eta_c^{\,q}\,\frac{\Gamma\!\left(\frac{q-\alpha}{\zeta},u\right)}{\Gamma\!\left(-\frac{\alpha}{\zeta},u\right)},\qquad u=\left(\frac{\eta_{\min}}{\eta_c}\right)^{\zeta},
\label{eq:moments}
\end{equation}
with $\Gamma(\cdot,\cdot)$ the upper incomplete gamma function. The Fang law is the case $\alpha=3/4$, $\zeta=1/4$, $\eta_c=A'^4$, for which the gamma indices are the integers $-3,1,5,9$ and every moment is elementary up to the exponential integral.

\begin{figure*}
\includegraphics[width=\textwidth]{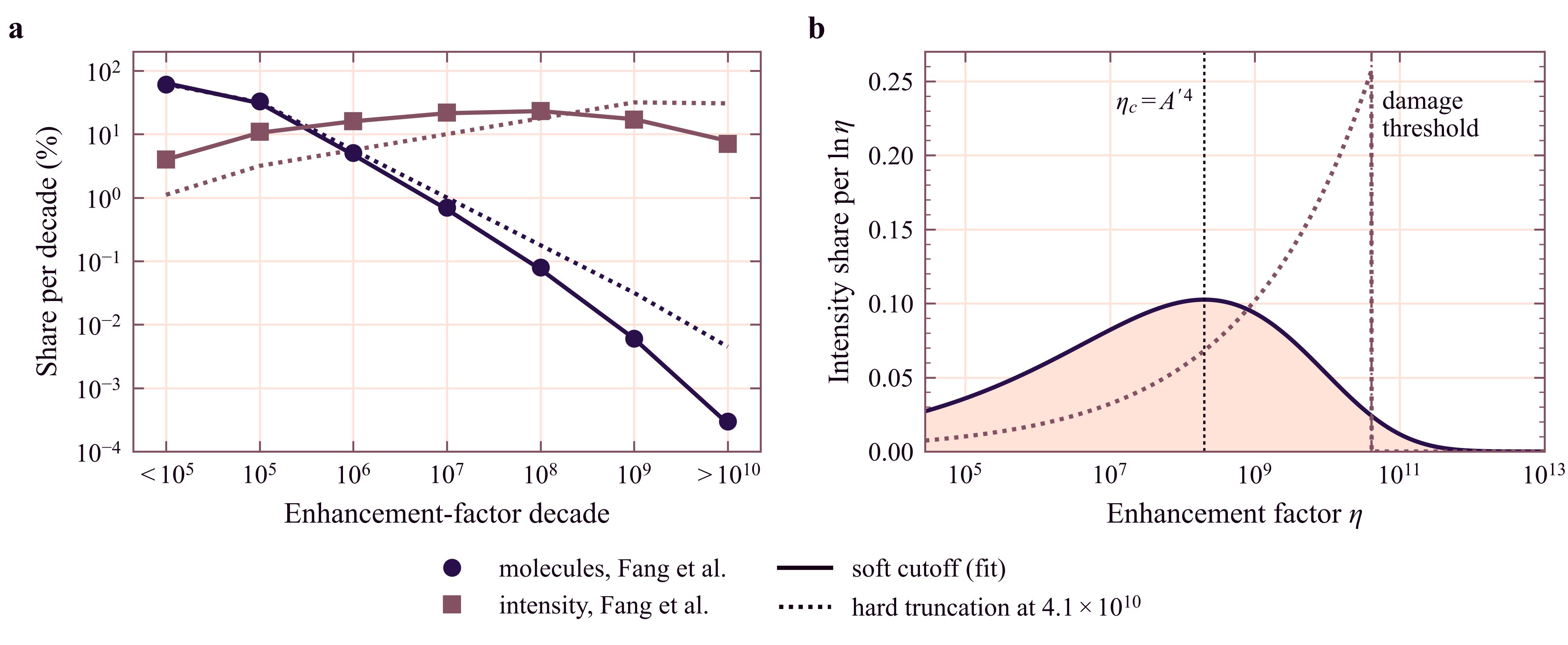}
\caption{Measured enhancement distribution of an AgFON substrate. (a) Percentage of molecules (circles) and of intensity (squares) per decade of enhancement factor, from Table~1 of Fang \textit{et al.},\cite{Fang2008} with the soft-cutoff law fitted here ($A'=119.07$, solid lines) and the same power law truncated sharply at the damage threshold $4.1\times10^{10}$ (dotted lines). (b) Intensity share per unit $\ln\eta$ for the soft cutoff (solid line, shaded) and the hard truncation (dotted line). The soft cutoff places the intensity maximum at $\eta_c=A'^4\approx2.0\times10^8$ (vertical dotted line), two decades below the damage threshold (vertical dash-dotted line).}
\label{fig:fang}
\end{figure*}

The scale $\eta_c=A'^4=2.0\times10^{8}$ is the characteristic gain scale of the soft cutoff; sites above it exist but become exponentially rare. The intensity per unit $\ln\eta$ is proportional to $\eta^{1/4}\exp(-\eta^{1/4}/A')$, which peaks at $\eta_c$ [Fig.~\ref{fig:fang}(b)]. Sites above $\eta_c$ are $3.9\times10^{-4}$ of all sites and produce 41\% of the signal, whereas sites above the damage threshold of $4.1\times10^{10}$ produce only 2.5\%. A model truncated sharply at the damage threshold places the intensity maximum at the truncation and overweights the extreme decade [Fig.~\ref{fig:fang}(a)].

\textbf{Lemma 2} (robust scales). For $\eta_{\min}\ll\eta_c$,
\begin{equation}
\Gw\to\eta_c\frac{\Gamma\!\left(\frac{2-\alpha}{\zeta}\right)}{\Gamma\!\left(\frac{1-\alpha}{\zeta}\right)},\qquad G_3=\frac{\E[g^3]}{\E[g^2]}\to\eta_c\frac{\Gamma\!\left(\frac{3-\alpha}{\zeta}\right)}{\Gamma\!\left(\frac{2-\alpha}{\zeta}\right)},
\label{eq:robust}
\end{equation}
independent of $\eta_{\min}$; for Fang, $\Gw\to24\,\eta_c$ and $G_3\to1680\,\eta_c$. At the fitted parameters the exact values are $\E[g]=8.1\times10^5$, $1+\CV^2=6610$ per site, $\Gw=5.38\times10^{9}$ and $G_3/\Gw=63$. Replacing the extrapolated $\eta_{\min}$ by the smallest measured gain ($1.6\times10^5$) changes $1+\CV^2$ by a factor 3.6 but $\Gw$ by only 6\%. Criteria written through $\Gw$ and $G_3$, in units of intensity, inherit this insensitivity to the poorly known lower tail, while criteria written as numbers of molecules do not.

\section{Exact weight concentration and the crossover}
\label{sec:convergence}

\subsection{Laplace representation}

Let $Q_n=\sum_i g_i^2/(\sum_i g_i)^2$ be the concentration of weights among $n$ independent contributions; $1/Q_n$ is the participation number. Its expectation follows from the Laplace representation of Fuchs, Joffe and Teugels,\cite{Fuchs2002}
\begin{equation}
\E[Q_n]=n\int_0^{\infty}t\,\varphi''(t)\,\varphi(t)^{\,n-1}\,dt,\qquad \varphi(t)=\E\,e^{-tg},
\label{eq:EQn}
\end{equation}
which we evaluate by quadrature for the fitted law (Table~\ref{tab:EQn}). Two classical limits bracket the result: $\E[Q_n]\to1-\alpha$ when the law is an untruncated power law with $\alpha<1$, and $n\E[Q_n]\to1+\CV^2$ when the variance is finite.\cite{McLeish1982,Fuchs2002} For the Fang law $n\E[Q_n]$ reaches 94\% of its limit only at $n=10^7$ sites and 99\% at $10^8$. A Monte Carlo estimate with 200 replicates fluctuates by up to about 20\% around the exact value from $n=10^5$ on, because the replicates rarely sample the tail.

\begin{table}
\caption{Exact $\E[Q_n]$ for the fitted Fang law and its ratio $\psi_n=n\E[Q_n]/(1+\CV^2)$ to the finite-variance limit, with $1+\CV^2=6610$. Bold: $\psi_n\ge0.9$.}
\label{tab:EQn}
\begin{ruledtabular}
\begin{tabular}{rrrr}
$n$ & $\E[Q_n]$ & $1/\E[Q_n]$ & $\psi_n$\\
\hline
$10$ & $0.346$ & $2.9$ & $5.2\times10^{-4}$\\
$10^3$ & $0.134$ & $7.5$ & $0.020$\\
$10^5$ & $0.0229$ & $44$ & $0.35$\\
$10^6$ & $4.72\times10^{-3}$ & $212$ & $0.71$\\
$10^7$ & $6.20\times10^{-4}$ & $1613$ & $\mathbf{0.94}$\\
$10^8$ & $6.56\times10^{-5}$ & $15248$ & $\mathbf{0.99}$\\
\end{tabular}
\end{ruledtabular}
\end{table}

\subsection{Hard and soft cutoffs}

\begin{figure*}
\includegraphics[width=\textwidth]{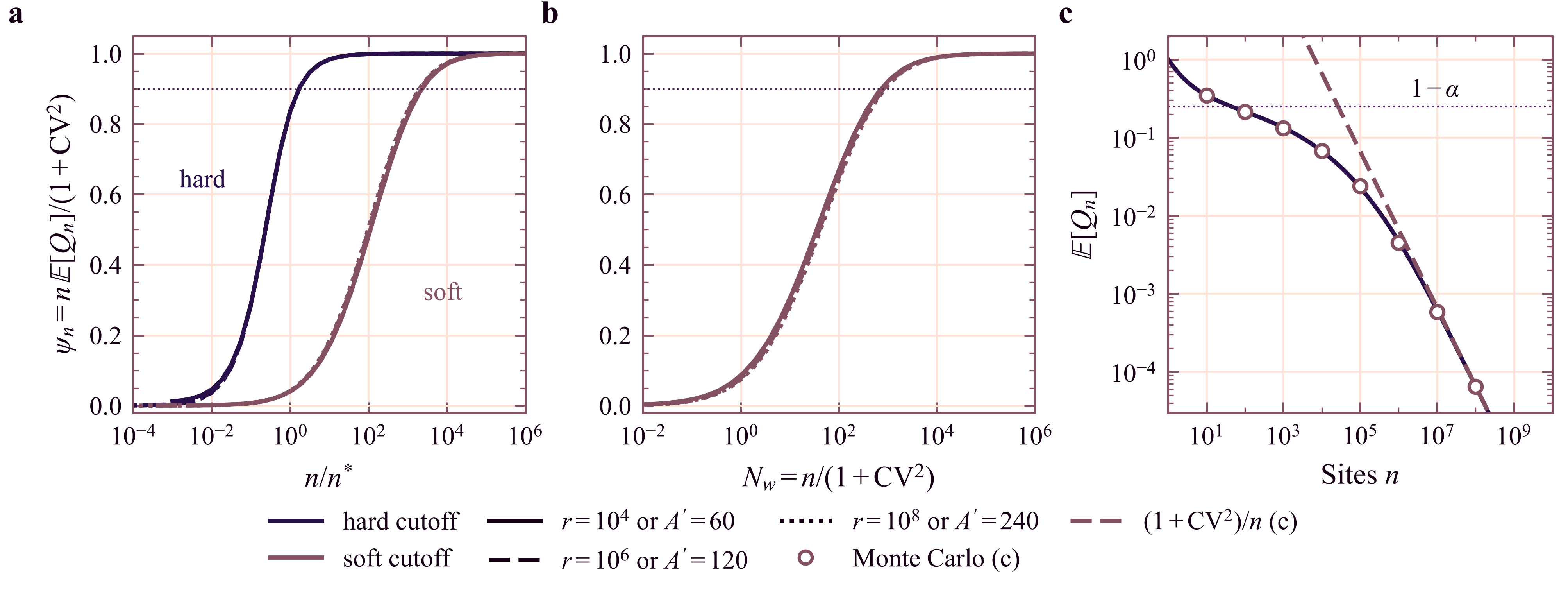}
\caption{Convergence of the weight concentration. (a) $\psi_n=n\E[Q_n]/(1+\CV^2)$ against $n/n^*$ for power laws ($\alpha=3/4$) with hard truncation at $r=10^4,10^6,10^8$ (dark lines) and with the soft cutoff of Fang for $A'=60,120,240$ (light lines); line style identifies the member of each family. Hard truncations collapse with $n^*=r^{\alpha}$; soft cutoffs, with $n^*=1/P(\eta>\eta_c)$, cross over about $2\times10^3$ times later. (b) The soft-cutoff curves against $\Nw=n/(1+\CV^2)$. The dotted line marks $\psi=0.9$. (c) Exact $\E[Q_n]$ from Eq.~\eqref{eq:EQn} for the Fang law (solid), Monte Carlo means with two standard errors (circles; 2000 replicates up to $n=10^7$, 200 at $10^8$), the finite-variance approximation $(1+\CV^2)/n$ (dashed) and the stable-law limit $1-\alpha$ (dotted). Panel (c) uses the closed-form fit $A'=119.07$; at $n=10^6$ the exact value is $4.72\times10^{-3}$ and the Monte Carlo mean $(4.48\pm0.22)\times10^{-3}$ (Table~\ref{tab:EQn}).}
\label{fig:conv}
\end{figure*}

We characterize the crossover with $\psi_n=n\E[Q_n]/(1+\CV^2)$, which runs from 0 to 1, and with $D_n=\E[Q_n]/(1-\alpha)$, which is close to 1 while the largest term dominates the sum. For a power law truncated sharply at $r=\eta_{\max}/\eta_{\min}$, $\psi_n$ collapses onto a single curve of $n/n^*$ with $n^*=r^{\alpha}$, to three decimals over four decades of $r$ [Fig.~\ref{fig:conv}(a)], and the crossover spans about one decade. This is the positive-variable, $\alpha<1$ analogue of the scaling $n_\times\propto l^{\alpha}$ found by Mantegna and Stanley for the truncated L\'evy flight.\cite{Mantegna1994}

The soft cutoff behaves differently. With $n^*=1/P(\eta>\eta_c)$, which equals 2575 for the fitted law, the dominance of extremes ends near $n^*$ ($D_n=0.5$ at about $0.5\,n^*$), but $\psi_n=0.9$ requires about $2\times10^3\,n^*$. The intermediate regime spans three and a half decades, consistent with the more gradual convergence reported for smoothly truncated L\'evy flights.\cite{Koponen1995} For the Fang law, a sharp truncation at the damage threshold would predict $\psi_n=0.9$ at $7.3\times10^4$ sites; the fitted soft cutoff requires $5.4\times10^6$, about 75 times more. The crossover occupies a wide band whose position depends on the shape of the cutoff, and only a measurement of the tail can fix that shape.

\subsection{Three sample scales}

For one layer of independent sites, three scales follow from Eq.~\eqref{eq:cv2} without the aggregate floor and from the skewness of a compound Poisson sum, $\gamma_1=G_3/\sqrt{I\Gw}$: (i) the cutoff is felt from $n^*\approx2.6\times10^3$ sites; (ii) a relative root-mean-square error $\varepsilon$ requires $I\ge\Gw/\varepsilon^2$, that is $5.4\times10^{11}$ or $6.6\times10^5$ sites for $\varepsilon=0.1$; (iii) a nearly symmetric distribution of the mean (skewness below 0.1, a conventional choice) requires $I\ge G_3^2/(0.01\,\Gw)=2.1\times10^{15}$, or $2.6\times10^9$ sites. Between the second and third scales the mean-square error is already small, but its distribution is strongly skewed: the typical measurement underestimates the mean and rare ones overshoot it. Intervals of the form mean $\pm1.96$ standard errors then have unequal one-sided error rates, with misses concentrated below the true mean; how far their two-sided coverage departs from the nominal value depends on the number of spectra and has to be computed for the case at hand.

\subsection{Dependence on the gain law}
\label{sec:otherlaws}

The identities of this section hold for any law with finite variance: $\E[Q_n]$ from Eq.~\eqref{eq:EQn}, its two limits and the use of $\Nw$ as variable. The numbers attached to them do not. The thresholds above were computed for one family ($\alpha=3/4$, $\zeta=1/4$). To see which conclusions depend on it, we repeated the calculation for structurally different laws, each scaled to the $\Gw$ of the corresponding Fang member: a stretched exponential with $\alpha=3/4$ and $\zeta=1/2$, a Pareto law with $\alpha=1/2$ and a hard cutoff, and lognormal laws with $\sigma=2$, 2.5 and 3 (Table~S7). Within each family the threshold $\psi=0.9$ in $\Nw$ is again nearly independent of scale over the 218-fold range of $\Gw$ spanned by the Fang members (143 to 157 for the stretched exponential, 8.3 to 8.4 for the Pareto law), but its value is set by the shape of the law: 8.4 for the Pareto law, 152 for the stretched exponential, 814 for Fang and 463 to $1.8\times10^4$ for the lognormal laws [Fig.~\ref{fig:robust}(a)]. The skewness threshold moves more, from $3.2\times10^2$ to $6.6\times10^9$. $\Nw$ therefore remains the natural variable, but the numbers attached to it are properties of the gain law and have to be recomputed from Eq.~\eqref{eq:EQn} for each substrate. The same applies within the Fang law to the part above the damage threshold, $4.1\times10^{10}$, where the soft cutoff is an extrapolation: those sites carry 2.5\% of $\E[g]$ but 67\% of $\E[g^2]$ and 98\% of $\E[g^3]$. Truncating the law there gives $\Gw=1.8\times10^9$, $1+\CV^2=2280$, a threshold $\psi=0.9$ at $\Nw=130$ instead of 814 and a skewness threshold of $7.8\times10^3$ instead of $3.9\times10^5$, so the thresholds rest largely on the extrapolated tail. The compositional bias does not: a species excluded above $10^8$ appears as 34.7\% with the truncated law against 34.2\% with the soft cutoff, because it depends on the intensity below $G_c$. Across laws of different shape it is law dependent: at the same $\Gw$, a species excluded above $10^8$ appears as 7\% (Pareto), 26\% (stretched exponential), 14\% to 36\% (lognormal) or 34\% (Fang) of an equimolar mixture.

\subsection{Correlated sites}
\label{sec:correlated}

The model treats site gains as independent given the aggregate, whereas gains around one hot spot are correlated because they share the geometry of a gap.\cite{LeRu2006JCP} For stationary correlation the variance of a sum of $n$ gains is $n\Var(g)\chi$ once $n$ is much larger than the correlated area, with $\chi=1+\sum_{h\ne0}\rho_g(h)$ the sum of the gain correlations over displacements. The site-tail term of Eq.~\eqref{eq:cv2}, and every criterion written in $\Nw$, then holds with $\Nw$ replaced by $\Nw/\chi$. The gain-weighted target and the identity $\Var(f)=p(1-p)\E[Q]$ of Sec.~\ref{sec:identifiability} do not assume independent gains; correlation enters only through $\E[Q]$ and the speed at which estimators converge.

\begin{figure*}
\includegraphics[width=\textwidth]{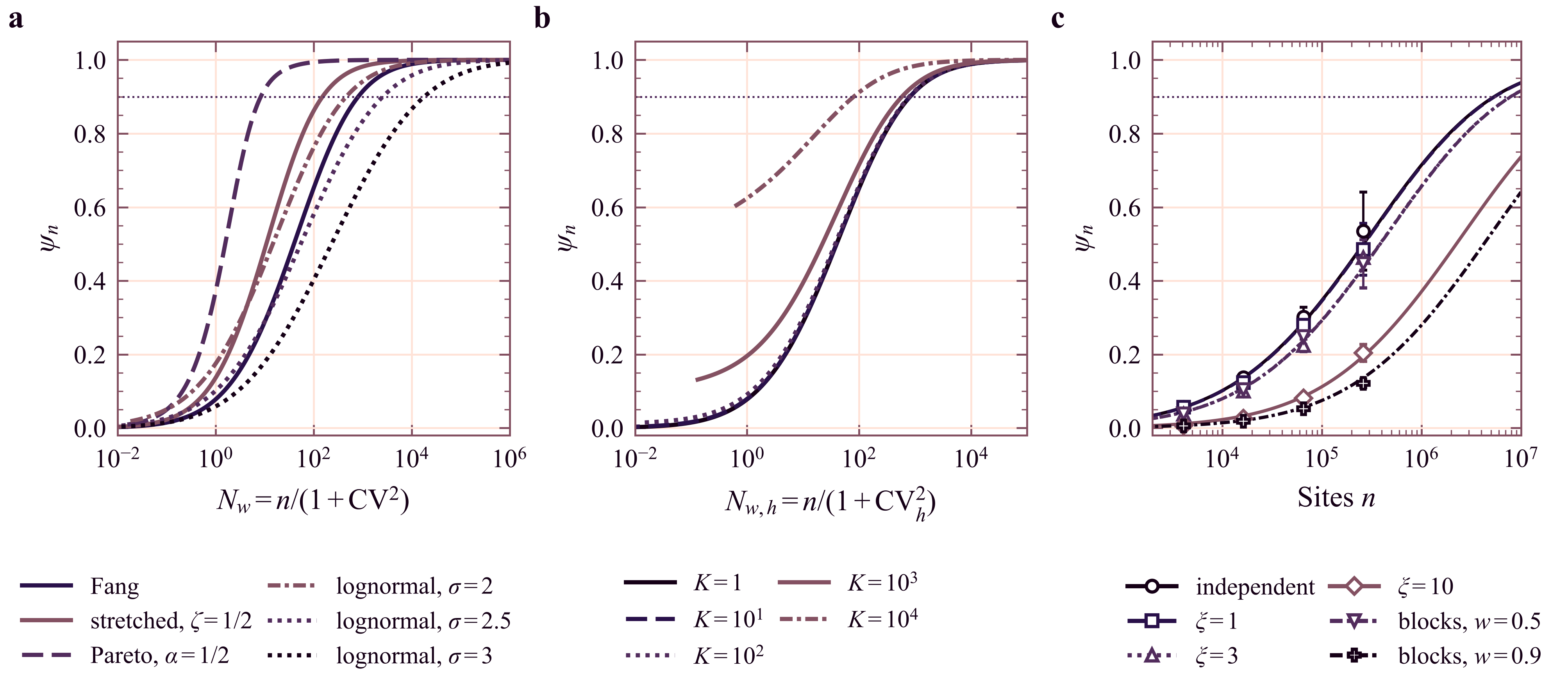}
\caption{Dependence of the convergence on the gain law, on site renewal and on spatial correlation. (a) $\psi_n$ against $\Nw$ for the fitted Fang law and for other laws with the same $\Gw=5.38\times10^9$: stretched exponential ($\zeta=1/2$), Pareto with $\alpha=1/2$ and a hard cutoff, and lognormal laws. (b) $\psi_n$ for the Fang law when each molecule averages $K$ independent sites during the acquisition (Sec.~\ref{sec:renewal}), against $N_{w,h}=n/(1+\CV_h^2)$. (c) $\psi_n$ for correlated sites on a square lattice (Sec.~\ref{sec:correlated}): lattice Monte Carlo with two standard errors (symbols) and the exact independent curve evaluated at $n/\chi$ (lines), for exponential correlation of range $\xi$ and for $8\times8$ blocks of weight $w$. Dotted lines mark $\psi=0.9$.}
\label{fig:robust}
\end{figure*}

To see how large $\chi$ can be and whether the crossover follows the same rescaling, we drew gains on a square lattice with one adsorbed molecule per site, as $g=F^{-1}[\Phi(z)]$ for the Fang law, with $z$ a Gaussian field of correlation $e^{-r/\xi}$ ($r$ in units of the mean spacing between adsorbed molecules) or with $8\times8$ blocks that share a weight $w$ of $z$ (Table~S19). The copula correlates gains much less than it correlates $z$, because the heavy tail decorrelates the largest values: $\rho_g=0.007$, 0.24 and 0.72 for $\rho_z=0.5$, 0.9 and 0.99. Hence $\chi=1.01$, 1.46 and 8.5 for $\xi=1$, 3 and 10, and 1.5 and 16 for blocks with $w=0.5$ and 0.9, against 64 for fully correlated blocks. Lattice Monte Carlo of $\psi_n$ follows the exact independent curve evaluated at $n/\chi$ [Fig.~\ref{fig:robust}(c)]: at $512^2$ sites, 0.204 against 0.195 for $\xi=10$ and 0.446 against 0.436 for $w=0.5$; the largest departure, $-11\%$, occurs for the strongest correlation ($w=0.9$). Thresholds in sites therefore scale by $\chi$: $\psi=0.9$ moves from $5.4\times10^6$ independent sites to $7.9\times10^6$ for $\xi=3$ and $4.6\times10^7$ for $\xi=10$. For the same reason the mean of fractions keeps its bias longer (0.43 instead of 0.37 at $128^2$ sites with $\xi=10$), whereas the ratio of means stays within 4.4\% of its target in every case, with no trend in $\chi$. Correlation lowers the effective number of independent contributions without changing the conclusions, and $\chi$ has to be estimated for each substrate, for instance from the spatial autocorrelation of single-molecule intensity maps. The Gaussian copula is one choice of dependence; a field derived from the electromagnetic solution of a gap would give other values of $\chi$.

\section{Representativeness criterion and thresholds in $N_w$}
\label{sec:criterion}

\subsection{Statement}

Consider $M$ spectra distributed over $B$ independent positions or batches, with common-factor dispersion $\CV_F$. The relative variance of the mean intensity of species $c$ generalizes Eq.~\eqref{eq:cv2},
\begin{equation}
\varepsilon_c^2=\frac{\CV_F^2}{B}+\frac{1+\CV_A^2}{M\kappa}+\frac{G^{\mathrm{tot}}_{w,c}}{MI_c}.
\label{eq:eps}
\end{equation}
For the ratio of means $\hat R=\bar S_B/\bar S_A$ of two species that share aggregates and the common factor, the compound Poisson covariance $\kappa\E[A^2]\E[T_A]\E[T_B]$ cancels the aggregate floor exactly, and the delta method gives
\begin{equation}
\Var(\ln\hat R)=\frac{1}{N_{w,A}}+\frac{1}{N_{w,B}},\qquad N_{w,c}=\frac{MI_c}{G^{\mathrm{tot}}_{w,c}}.
\label{eq:ratio}
\end{equation}
A Monte Carlo check with lognormal site gains ($\sigma=1$, used only to test the algebra), $\kappa=20$ and $\sigma_A=1$ gave $\Var(\ln\hat R)=1.18\times10^{-3}$ for means of 20 spectra against $1.11\times10^{-3}$ predicted; the per-spectrum $\CV^2$ of one species, which includes the floor, was six times larger than that of the ratio.

Because $I_c$ and $G_{w,c}$ appear only as a ratio, both may be expressed in detector counts. The site-tail part of the criterion then needs one number per species,
\begin{equation}
\Nw=\frac{C_{\mathrm{tot}}}{\hat s_w},\qquad \hat s_w=\frac{\E[s^2]}{\E[s]},
\label{eq:Nw}
\end{equation}
where $C_{\mathrm{tot}}$ is the total band count summed over all spectra and $s$ is the intensity of single-molecule events of that species recorded on the same substrate, in the same band and under the same acquisition conditions. $\Nw$ is the number of molecule equivalents that the measurement contains. It requires neither cross sections nor absolute enhancement factors, but it does require a single-molecule calibration and, as shown below, a parametric fit of its upper tail. The floor and common-factor terms of Eq.~\eqref{eq:eps} are not governed by $\Nw$ and must be assessed separately unless they cancel, as in a ratio.

\subsection{Thresholds}

Expressed in $\Nw$, the thresholds of Sec.~\ref{sec:convergence} nearly collapse across the family [Fig.~\ref{fig:conv}(b)]. For $A'$ between 60 and 240 and $\eta_{\min}$ between $2.8\times10^4$ and $1.6\times10^5$, $\psi=0.9$ falls at $\Nw$ between 644 and 862, and the skewness threshold at $\Nw$ between $2.5\times10^5$ and $4.4\times10^5$ (factors of 1.3 and 1.8), although $\eta_c$ varies 256-fold; in numbers of sites the first threshold varies by a factor of about 270. For the fitted law the values are 814 and $3.9\times10^5$. These thresholds are conventions on exact model quantities ($\psi_n$ and the skewness); the coverage of a given interval procedure also depends on the number of spectra and should be simulated for the design at hand. The rules are:
(i) precision $\varepsilon$ requires $\Nw\ge1/\varepsilon^2$ for each term of a ratio;
(ii) replicate variances understate the variance of the formula over a wide range: without noise, the median ratio of the sample variance of the spectra to the model variance was 0.09 to 0.11 at a total $\Nw\approx8$, 0.25 to 0.30 at 81, 0.49 to 0.55 at 814, 0.73 to 0.75 at $8.1\times10^3$ and 0.81 to 0.92 at $8.1\times10^4$, for 10 or 100 spectra (Table~S14), so replicates look better than they are far above the threshold $\psi=0.9$ (the sample variance is unbiased in expectation, but its own distribution is set by higher moments of the law and its median approaches the expectation slowly);
(iii) below $\Nw\approx4\times10^5$ the mean remains skewed, and intervals are better taken from quantiles of the model than from a symmetric Gaussian;
(iv) accuracy cannot be estimated from the spectra and needs an internal standard with the same accessibility or a calibration at the same coverage (Sec.~\ref{sec:calibration}); (v) with correlated sites every rule applies to $\Nw/\chi$ (Sec.~\ref{sec:correlated}).
The thresholds hold for $\alpha=3/4$ and $\zeta=1/4$; other laws give different values (Sec.~\ref{sec:otherlaws}).

The criterion deliberately avoids the coefficient of variation between replicates. Below the Gaussian scale, the sample variance of a few hundred spectra does not estimate the true variance: in a simulated concentration series with 600 spectra per level, a least-squares fit of $\CV^2$ against $1/I$ recovered a slope of $0.16\,\Gw$ and an intercept of 1.08 against a true floor of 0.064.

\subsection{Measuring $\hat s_w$}

The naive estimator $\sum s^2/\sum s$ over single-molecule events fails for the same reason. Drawing events above a threshold $\tau$ from the Fang law, it underestimated $\Gw$ by factors of 1.7 to 23 with up to $10^4$ events. A maximum-likelihood fit of the family to the events above $\tau$ (one free parameter, $\eta_c$, with $\alpha$ and $\beta$ fixed) recovered the median from $10^4$ events with a 10th to 90th percentile range of 0.76 to 1.35 of the true value ($\tau=10^6$), narrowing to 0.89 to 1.13 with $10^5$ events. Single-molecule events can be obtained with bianalyte statistics\cite{Etchegoin2007AC} or digital counting;\cite{Bi2024} Etchegoin \textit{et al.}\ showed that identifying them requires event statistics and not only low concentration.\cite{Etchegoin2007AC}

These ranges are conditional on the family. When the events come from another law, the fit is biased whatever the number of events (Table~S8). The Fang fit to its own events had median $\hat G_w/\Gw$ between 0.94 and 1.02. Fitted to events from lognormal laws ($\sigma=2.5$ or 3, same $\Gw$), it gave medians between 0.34 and 20, and with $\sigma=2.5$ and $\tau=10^6$ every fit ran to $\eta_c\to\infty$; fitted to a stretched exponential it overestimated $\Gw$ by factors of 37 to 154. A two-parameter lognormal fitted to Fang events overestimated $\Gw$ by factors of 67 to $3.5\times10^4$, because the data above $\tau$ do not constrain its extrapolated tail. Since $\Nw\propto1/\hat s_w$, these errors pass inversely to $\Nw$, and the threshold against which $\Nw$ is judged also changes with the law (Sec.~\ref{sec:otherlaws}). The functional form of the gain law has to be checked before $\Nw$ is used quantitatively, for example by comparing the event histogram with the fitted law over the decades above $\tau$; the isotopologue observable of Sec.~\ref{sec:identifiability} measures $\E[Q]$ without assuming a law.

\section{Compositional estimators and their targets}
\label{sec:estimators}

We now consider two species A and B in a 50:50 mixture with equal affinity, where B is excluded from sites with $g>G_c$. The aggregate level cancels in ratios (Sec.~\ref{sec:criterion}) and is omitted.

\subsection{Gain-weighted bias in closed form}

At low coverage the asymptotic ratio of the signals of B and A is the fraction of intensity generated below $G_c$. With Lemma 1 and $(1-\alpha)/\zeta=1$ for the Fang law,
\begin{equation}
R(G_c)=1-\exp\!\left[-\frac{G_c^{1/4}-\eta_{\min}^{1/4}}{A'}\right],
\label{eq:RGc}
\end{equation}
with inverse $G_c=\left[\eta_{\min}^{1/4}-A'\ln(1-R)\right]^{4}$.
For $G_c=10^7$, $10^8$, $10^9$ and $10^{10}$, $R=0.305$, 0.519, 0.750 and 0.922, and the apparent fraction of B in the equimolar mixture, $\finf=R/(1+R)$, is 0.234, 0.342, 0.428 and 0.480. A species excluded from sites above $10^8$, which are $8\times10^{-4}$ of all sites, appears as about 34\% of the mixture instead of 50\%. These numbers assume abrupt exclusion, equal affinity and equal cross sections, and a postulated $G_c$; they illustrate the size of the effect rather than describe a specific analyte, and they are a bias only when calibration and sample differ in accessibility. The sharpness of exclusion matters little: with $\nu=1$, 2 or 4 in Eq.~\eqref{eq:occupancy} instead of abrupt exclusion, $\finf$ changes by at most 0.009 for $G_c$ between $10^7$ and $10^{10}$, and by $1.8\times10^{-3}$ at $10^8$ (Table~S20). An order of magnitude for $G_c$ follows from the gap dependence of the field. Between closely spaced metal structures, $|E|^2$ at the gap center falls roughly as $a^{-p}$ with $p\approx1.2$ to 1.5 for gaps $a$ of 1 to 10~nm,\cite{McMahon2011} so the gain scales as $a^{-2p}$. If the highest gains of the substrate, up to the damage threshold of $4.1\times10^{10}$,\cite{Fang2008} occur in gaps of $a_{\min}=1$ to 2~nm, the widths needed for single-molecule SERS with nanosphere dimers,\cite{Schuknecht2023} a molecule of size $d>a_{\min}$ reaches at most $G_c\approx4.1\times10^{10}(a_{\min}/d)^{2p}$. A small molecule ($d\le1$~nm) is then not excluded. A protein of 5~nm, about the size of streptavidin,\cite{Schuknecht2023} gives $G_c$ between $3\times10^8$ and $5\times10^9$ and an apparent fraction between 39\% and 47\%; the 34\% of $G_c=10^8$ corresponds to analytes of about 8~nm with $a_{\min}=1$~nm (Table~S9). The estimate ignores the shape of the gap, partial insertion and the extent of the field over the molecule, and is a range, not a prediction. The range is dominated by the exponent $p$: $\partial\ln G_c/\partial p=2\ln(a_{\min}/d)$, so for $d=5$~nm and $a_{\min}=1$~nm, $p$ between 1.0 and 2.0 moves $G_c$ from $1.6\times10^9$ to $6.6\times10^7$ and the apparent fraction from 0.44 to 0.32 (Table~S21). A value of $G_c$ for a given analyte and substrate requires an electromagnetic calculation of that system, which is outside the scope of this work. The adsorbed fraction is essentially unchanged (0.500), because the excluded sites are few; an adsorption measurement by counting does not see this bias. $R(10^8)$ stays between 0.48 and 0.58 under every source of uncertainty examined: rounding of the table, the choice of $\eta_{\min}$, and the absolute gain calibration. Within the Fang family no other number in this work is as insensitive to the inputs; across laws of different shape at the same $\Gw$ it ranges from 0.08 to 0.57 (Sec.~\ref{sec:otherlaws}). The inverse gives a route to $G_c$ from a measured bias. With competitive occupancy [Eq.~\eqref{eq:occupancy}, equal affinities], $\finf$ for $G_c=10^8$ stays within 2\% of its low-coverage value up to a mean site coverage of 0.1, falls by 9.5\% at 0.5 and by 20\% at 0.9, and tends to 0.260 at saturation, where B competes only for the sites it can enter (Table~S16). The gain-weighted composition, and with it the "true spectrum" of the sample, therefore depends on concentration. The moment formulas themselves hold at any coverage: occupancy with probability $\theta$ multiplies the compound Poisson variance by $1-\theta\,\E[g]^2/\E[g^2]$, which differs from 1 by less than $2\times10^{-4}$ for this law. Biases can also cancel by coincidence. In a calculation with smooth exclusion ($\nu=2$ in Eq.~\eqref{eq:occupancy}) and a three times larger affinity for B, adsorption pushes B up and gain weighting pushes it down; at high coverage the result is 0.459, close to the true 0.5. An apparent agreement of this kind does not validate a method.

\subsection{Ratio of means and mean of fractions}

The ratio of means, $\sum_iS_{B,i}/\sum_i(S_{A,i}+S_{B,i})$, converges to $\finf$ with a variance that falls with the total $\Nw$. The per-spectrum fraction $f=S_B/(S_A+S_B)$ behaves differently. Using $1/x=\int_0^\infty e^{-tx}dt$ for independent compound Poisson sums,
\begin{equation}
\begin{split}
\E[f\mid S>0]=\frac{1}{1-e^{-\lambda_A-\lambda_B}}\int_0^{\infty}&\varphi_A(t)\,\varphi_B(t)\\
&\times\lambda_B\,\E\!\left[g_Be^{-tg_B}\right]dt,
\end{split}
\label{eq:Ef}
\end{equation}
with $\varphi_c(t)=\exp\{-\lambda_c[1-\E e^{-tg_c}]\}$ and $\lambda_c$ the mean number of molecules of $c$ per spectrum. Empty spectra are excluded; for the cases computed here $e^{-\lambda_A-\lambda_B}$ is negligible. When $\lambda\to\infty$, $\E[f]\to\finf$; when $\lambda\to0$, each nonempty spectrum holds one molecule and $\E[f\mid S>0]$ tends to the adsorbed fraction. The mean of fractions thus interpolates between two compositions [Fig.~\ref{fig:est}(a)], and between them it corresponds to neither. Eq.~\eqref{eq:Ef} agreed with Monte Carlo to within $6\times10^{-4}$ at $\lambda_A=10^2$, $10^3$ and $10^4$. For $G_c=10^8$ the relative bias with respect to $\finf$ is 20\%, 7\%, 1.6\% and 0.25\% at $\Nw=0.15$, 1.5, 15 and 151 per spectrum. The bias depends on $\Nw$ per spectrum and does not decrease with the number of spectra.

Normalizing each spectrum (by area, by L2 norm or by a reference band) and then averaging is an estimator of this per-spectrum type. With reference spectra of unit area, area normalization is exactly the mean of fractions. L2 normalization weights each spectrum by the inverse norm of its fitted spectrum, so band shapes enter only through the norms of the two references and their overlap. In simulations with three bands per species (Table~S17), overlapping references (correlation 0.72) changed the L2 estimate by at most 0.005, and references with a norm ratio of 0.21 by up to 0.04; both estimates converged, as $M$ grew, to values fixed by the number of molecules per spectrum (0.47, 0.41 and 0.37 for area normalization at $10^2$, $10^3$ and $10^4$ molecules of each species). The median and the 25\% trimmed mean behave the same way with larger biases (Table~\ref{tab:estimators}; trimmed mean 0.137, 0.083 and 0.035 at $M=1000$ for the three values of $\lambda_A$), and the geometric mean with slightly smaller ones (0.117, 0.060 and 0.020); none decreases with $M$. The intensity-weighted mean of fractions, $\sum_i(S_{A,i}+S_{B,i})f_i/\sum_i(S_{A,i}+S_{B,i})$, is algebraically identical to the ratio of means and is the only one of the aggregations examined here that is consistent for $\finf$.

\begin{table}
\caption{Absolute bias with respect to $\finf=0.342$ ($G_c=10^8$) of three estimators, from 400 replicates of $M$ spectra; $n_w$ is $\Nw$ per spectrum. Only the ratio of means (bold) loses its bias as $M$ grows.}
\label{tab:estimators}
\begin{ruledtabular}
\begin{tabular}{rrrrr}
$n_w$ & $M$ & Ratio of means & Mean of fractions & Median\\
\hline
$0.0151$ & $10$ & $\mathbf{+0.068}$ & $+0.131$ & $+0.134$\\
$0.0151$ & $1000$ & $\mathbf{+0.006}$ & $+0.130$ & $+0.138$\\
$0.151$ & $10$ & $\mathbf{+0.021}$ & $+0.069$ & $+0.082$\\
$0.151$ & $1000$ & $\mathbf{-0.002}$ & $+0.070$ & $+0.085$\\
$1.51$ & $10$ & $\mathbf{+0.007}$ & $+0.025$ & $+0.035$\\
$1.51$ & $1000$ & $\mathbf{+0.001}$ & $+0.025$ & $+0.037$\\
\end{tabular}
\end{ruledtabular}
\end{table}

\subsection{Mean of ratios}

\begin{figure*}
\includegraphics[width=\textwidth]{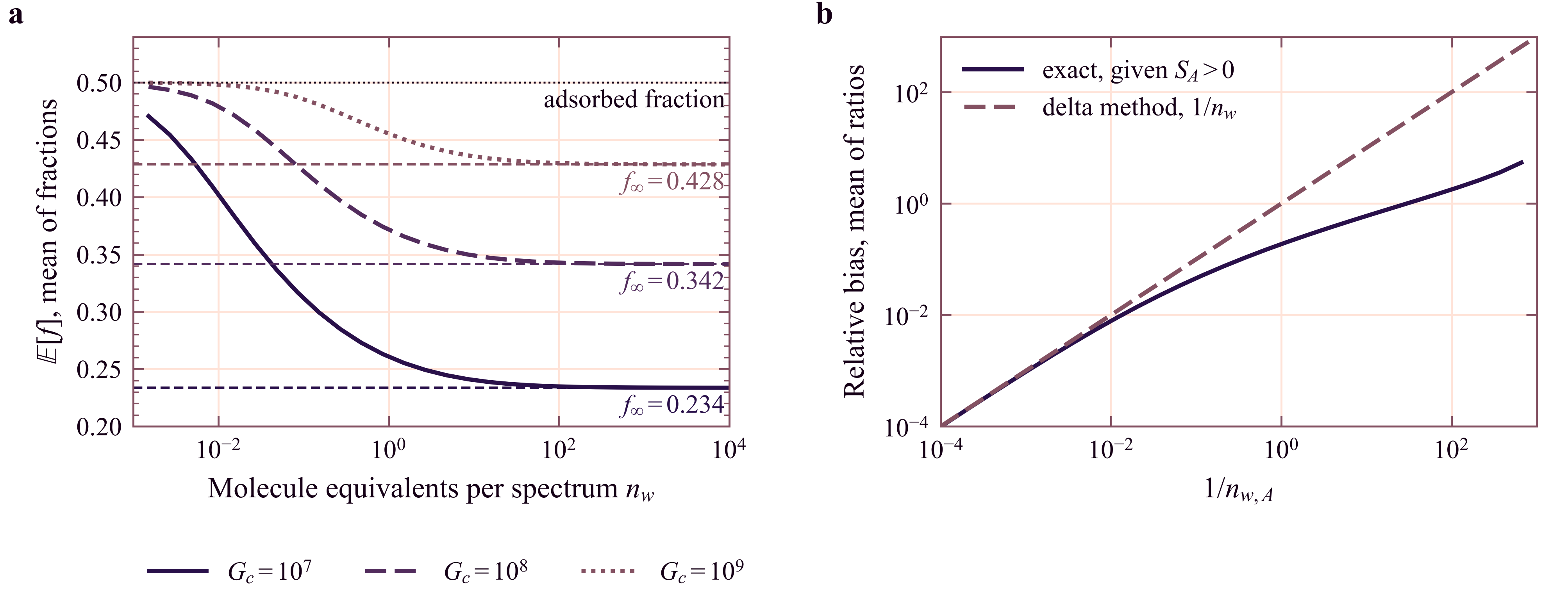}
\caption{Targets and biases of compositional estimators in an equimolar mixture where species B is excluded from sites with $g>G_c$. (a) Exact mean of per-spectrum fractions, Eq.~\eqref{eq:Ef}, against molecule equivalents per spectrum ($n_w$, that is, $\Nw$ for one spectrum) for $G_c=10^7$, $10^8$ and $10^9$. Dashed lines: gain-weighted targets $\finf$, reached by the ratio of means; dotted line: adsorbed fraction 0.5. (b) Exact relative bias of the mean of ratios conditional on $S_A>0$, compared with the delta-method value $1/N_{w,A}$.}
\label{fig:est}
\end{figure*}

Because $P(S_A=0)=e^{-\lambda_A}>0$, $\E[1/S_A]$ is infinite and the mean of per-spectrum ratios $S_B/S_A$ has no finite expectation. Discarding spectra with a small denominator, as is done in practice, is a selection. Conditional on $S_A>0$ the same Laplace representation gives the exact bias relative to the asymptotic ratio of means: 0.149, 0.034 and 0.0055 at $N_{w,A}=1.5$, 15 and 151 per spectrum. It approaches the delta-method value $1/N_{w,A}$ from below and stays far below it while $N_{w,A}<10^2$ [Fig.~\ref{fig:est}(b)], which is the same separation of regimes found in Sec.~\ref{sec:convergence}. The bias does not depend on $G_c$, because it comes only from $\E[1/S_A]$.

\subsection{Intraspecies band ratios}

For two bands $k$ and $l$ of one species, let $\Delta=\ln\rho_k-\ln\rho_l$ be the per-molecule difference in gain or orientation between the bands. If $\Delta$ is independent of $g$ with zero mean and small dispersion,
\begin{equation}
\Var(\ln R_{kl})=\sigma_\Delta^2\,\E[Q_n]
\label{eq:intra}
\end{equation}
to first order in $\Delta$. With $\sigma_\Delta=0.2$, Monte Carlo gave $8.46\times10^{-3}$, $5.26\times10^{-3}$ and $2.55\times10^{-3}$ for $10^2$, $10^3$ and $10^4$ molecules against $8.60\times10^{-3}$, $5.37\times10^{-3}$ and $2.70\times10^{-3}$ predicted. If instead $\Delta$ is correlated with the gain, for example through a resonance shift in narrower gaps, the ratio becomes biased and the bias grows with the number of molecules (mean $\ln R$ of 0.55, 0.79 and 0.96 for $\Delta\propto\ln g$ with the same dispersion), because the gain-weighted mean explores more of the tail. A band ratio that drifts with concentration does not, by itself, indicate a chemical change. These two signatures, a falling variance and a drifting mean of $\ln R$, are examined in Sec.~\ref{sec:ils}.

\subsection{Competitive adsorption}

With $m$ sites per spectrum and competitive Langmuir occupancy, mutual exclusion creates almost no correlation between $\ln S_A$ and $\ln S_B$ (between $-0.018$ and 0.027 across the cases computed), because the two species occupy different sites with independent gains. Competition changes the target $\finf$ through coverage but not the statistics of the estimators, which justifies the independence used in Eq.~\eqref{eq:Ef}. Correlations appear only if the number of available sites varies between spectra (positive), if total coverage saturates (negative), or through the shared aggregate factor, which cancels in ratios.

\subsection{When calibration removes the bias}
\label{sec:calibration}

For any per-site factor $h_c$ that multiplies the signal of species $c$ (cross section, orientation, band-dependent gain), linearity gives the target of the ratio of means as $x_B\E[gh_Ba_B]/(x_A\E[gh_Aa_A]+x_B\E[gh_Ba_B])$, with expectations over occupied sites. A standard recorded under the same joint law of gain, $h_c$, accessibility and coverage reproduces each expectation and removes the bias whatever the cross sections; this is the condition under which an internal standard works.\cite{Zhang2005} The bias returns when standard and sample differ in one of these factors (Table~S22). Calibrating at a site coverage of 0.01 and measuring at 0.5 or 0.9 underestimates $x_B/x_A$ by 14\% and 28\%, through competitive occupancy. A substrate region whose $A'$ is 10\% lower or higher than that of the calibration region shifts $R(10^8)$ by $+7\%$ or $-6\%$, whereas a map averaging two such regions moves it by $-0.2\%$. A factor correlated with gain, $h\propto g^{\pm0.1}$, as a resonance shift in narrower gaps could produce, changes $R$ by $\pm28\%$ and biases the estimate whenever standard and sample sample different parts of the gain distribution. Additive noise does not bias the ratio of means: at signal-to-noise ratios per spectrum of 100, 20 and 5 its bias stayed within one standard error of zero (at most $0.0015\pm0.0023$), whereas the mean of fractions kept its bias of 0.07 down to a ratio of 20 and became unstable at 5.

\section{Digital versus analog quantification}
\label{sec:digital}

At very low concentration, digital counting classifies each voxel as positive or negative and infers the concentration from the positive fraction.\cite{Bi2024,Schorr2024} In the model, let voxels hold Poisson($\mu$) molecules with Fang gains and be positive when their signal exceeds $\tau$, with $p_{\mathrm{det}}=P(g>\tau)$ and $m=\mu p_{\mathrm{det}}$. The digital estimator $\hat\mu=-\ln(1-\hat p)/p_{\mathrm{det}}$ over $M$ voxels has relative variance $(e^m-1)/(Mm^2)$, which tends to $1/(M\mu p_{\mathrm{det}})$ for small $m$. The analog estimator, the mean signal divided by $\E[g]$, has relative variance $(1+\CV^2)/(M\mu)$. The ratio of the two relative variances at low occupancy is
\begin{equation}
\frac{\varepsilon^2_{\mathrm{analog}}}{\varepsilon^2_{\mathrm{digital}}}\to(1+\CV^2)\,p_{\mathrm{det}},
\label{eq:dig}
\end{equation}
equal to 362, 49 and 5.3 for $\tau=10^6$, $10^7$ and $10^8$ ($p_{\mathrm{det}}=0.055$, $7.3\times10^{-3}$ and $8\times10^{-4}$). This compares the threshold estimator with the sample mean, not with an efficient analog estimator: a likelihood estimator using the same known law and the full intensities could do at least as well as the binary one. The factors measure how much information the sample mean wastes on the tail, and they ignore blanks and noise at the threshold, so they are not detection limits in the analytical sense. They belong to the Fang substrate and should not be compared directly with the 16-fold improvement in detection limit reported for digital counting in flow on a different system.\cite{Schorr2024}

Three further results are given in the supplementary material. The threshold estimator reaches 50\% to 95\% of the Cram\'er-Rao bound of the full intensity distribution with additive noise, against 0.1\% to 8\% for the sample mean (Table~S10). With $10^3$ voxels the typical squared error of counting is at most about 10 times smaller than that of the mean, because the asymptotic factor needs many more voxels (Table~S11). Inverting the full curve $P(S>\tau\mid\mu)$ with a ladder of three thresholds covers 1.6 to 398 molecules per voxel at 10\% precision, whereas the analog mean reaches that precision only from about 660 molecules per voxel (Fig.~S3).

\section{Comparison with interlaboratory data}
\label{sec:ils}

\subsection{Data and plan}

The European interlaboratory study of Fornasaro \textit{et al.}\cite{Fornasaro2020,ILSdata} measured adenine with six methods (silver and gold colloids, cAg and cAu, and solid silver and gold substrates, sAg and sAu, at 532 or 785~nm) in 15 laboratories, giving 39 method-laboratory cells with 14 nonzero concentrations and blanks. We audited the 3516 deposited spectra, excluded 4 pairs of identical spectra and 7 spectra with a saturated plateau, and used 3501. Intensities were compared only within a laboratory and method. The analysis plan, including the primary test, was written before any outcome was computed and is reproduced in the supplementary material; it is an internal record, not a deposited pre-registration, and its date cannot be verified independently; two checks added afterwards, the additive-noise estimate for band ratios and the comparison of adenine and blank spectra in the principal component analysis, are labeled as such in the code. Band heights were taken as the maximum in a window (715 to 755 and 1315 to 1350~cm$^{-1}$) minus a linear baseline between the minima of two flanking windows; in revision we also used fitted Lorentzian areas and integrated areas. With one species, the data can probe the variability mechanism (Taylor exponent), the structure of fluctuations and intraspecies band ratios, but not the tail predictions. Two flaws of the plan were recognized only after the outcomes were computed, and we report them rather than replace the plan. The primary test, a two-sided permutation of method labels between the three methods classified as heteroscedastic and the other three, admits only 20 partitions, so its smallest attainable two-sided $p$ was 0.1 and it had no power at the 5\% level whatever the data; a power calculation before the analysis would have shown this. The success criterion, 95\% intervals compatible with $0\le\beta\le2$ in at least 80\% of cells, could not have failed with intervals of median width 1.3.

\subsection{Mean-variance exponent}

The height of the 733~cm$^{-1}$ band (local baseline) gave, for each cell, the slope $\beta$ of $\ln\Var$ against $\ln$ mean over the adenine levels [Fig.~\ref{fig:ils}(a)]. The model allows $0\le\beta\le2$: 0 for additive noise, 1 for the site tail or occupancy at fixed gain law, 2 for the aggregate floor and common factors. The median was 1.76, and 72\% of point estimates lay between 0 and 2. Fornasaro \textit{et al.}\ classified three methods as heteroscedastic;\cite{Fornasaro2020} their mean $\beta$ exceeded that of the other three by 0.25, in the predicted direction. Because almost any combination of additive and multiplicative noise gives $0\le\beta\le2$, this comparison checks compatibility and cannot discriminate the model from simpler alternatives. The planned test is not conclusive (exact two-sided $p=0.4$; one-sided $p=0.2$, not planned), and could not have been (Sec.~\ref{sec:ils}\,A). The success criterion is met by all 39 intervals; more informative are the values the intervals exclude (Table~S12). They exclude 0 in 37 of 39 cells, 1 in 25 and 2 in 9, with a median width of 1.3. Errors in the level means dilute the slope toward zero; a heteroscedastic SIMEX correction raises the median $\beta$ from 1.76 to 1.84, and fitted Lorentzian or integrated band areas give medians of 1.80 and 1.72, so neither the dilution nor the positive bias of a window maximum at low signal changes the conclusion.

Three observations matter for the model. First, $\beta$ near 2 dominates, so the deposited spectra are in the regime of the aggregate floor and common factors. Principal component analysis of deviations from the level mean agrees: PC1 explains 94\% to 99\% of the variance in every method and resembles a scaling of the whole spectrum (background plus adenine) more than the adenine spectrum, as expected for the rank-one common factor $F$. With one species the signal covariance of Sec.~\ref{sec:model} has rank one, so variance beyond PC1 must come from noise, baseline changes or band-dependent gain; PC2 (Table~S4) is where a second species would also appear. Second, one cell (cAg@532, lowest counts) has $\beta\approx0$, consistent with additive noise. Third, 28\% of point estimates exceed 2, and two cAg@785 cells reach $\beta=2.85$ (95\% confidence interval 1.71 to 3.99) and 3.23 (1.95 to 4.52); both intervals include 2, and with 39 cells and no multiplicity correction none of them alone establishes $\beta>2$. The model does not allow $\beta>2$, so a systematic excess would point to a missing mechanism; a candidate mechanism is analyte-induced aggregation of the colloid, which would make $\kappa$ and $\CV_A$ depend on concentration. This remains an open hypothesis: it is not part of the model, and testing it would need aggregate counts or light-scattering measurements at each concentration, which the deposited data do not contain. In the solid substrates, position-to-position variation within a substrate corresponded to a coefficient of variation of about 15\% to 50\%, and the fraction of variance between substrates reached 0.70 to 0.84 for sAu@785 in five of six laboratories, so positions on one substrate do not replace independent substrates.

\subsection{Intraspecies band ratio}

\begin{figure*}
\includegraphics[width=\textwidth]{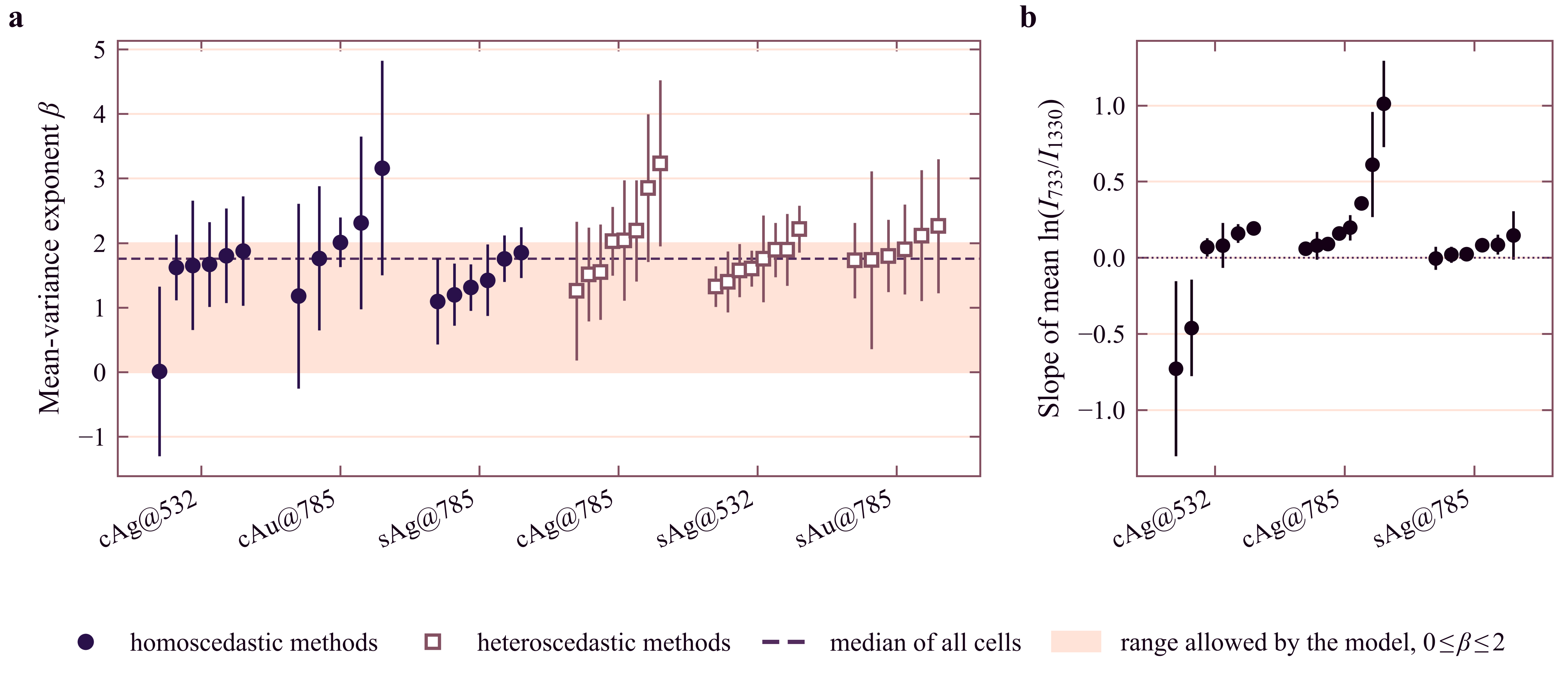}
\caption{Interlaboratory adenine data.\cite{Fornasaro2020,ILSdata} (a) Mean-variance exponent $\beta$ of the 733~cm$^{-1}$ band per method-laboratory cell, with 95\% confidence intervals, grouped by method; filled circles, methods classified as homoscedastic by Fornasaro \textit{et al.}; open squares, heteroscedastic. Shaded band, range allowed by the model; dashed line, median of all cells. (b) Slope of the mean of $\ln(I_{733}/I_{1330})$ against $\ln$(concentration) per cell, with 95\% confidence intervals. A slope of zero corresponds to a concentration-invariant band ratio.}
\label{fig:ils}
\end{figure*}

For the ratio of the 733 and 1330~cm$^{-1}$ bands in the 20 cells of the three methods in which the 1330~cm$^{-1}$ band is visible in the mean spectrum (cAg@532, cAg@785 and sAg@785, a rule fixed in the plan), the variance of $\ln R$ decreased with concentration in 18 cells (confidence interval entirely negative in 9). The sign agrees with Eq.~\eqref{eq:intra}, but improving signal-to-noise predicts the same sign, and Eq.~\eqref{eq:intra} describes site-tail fluctuations whereas Sec.~\ref{sec:ils}\,B places these data in the regime of common factors. Additive noise estimated from blanks (19 cells; one has only two blank spectra) explains, as a median over levels, less than 10\% of $\Var(\ln R)$ in 10 of them, between 10\% and 50\% in 5, and half or more in 4. A decrease of this kind is also expected from improving signal-to-noise, so it is informative only where additive noise is small, about half of the cells. Equation~\eqref{eq:intra} also bounds the decline: in the finite-variance regime $\E[Q_n]$ falls at most as $1/n$, so the log-log slope of $\Var(\ln R)$ against concentration should lie between $-1$ and 0, whereas additive noise alone gives $-2$. The median slope is $-0.89$ with window maxima, $-1.36$ with fitted Lorentzian areas and $-1.11$ with integrated areas, so for two of the three band measures the typical cell declines faster than the model allows; two, four and one cells, respectively, have intervals entirely below $-1$ (cAg@785/P01 and sAg@785/P01 with window maxima, slopes $-3.03$ and $-2.32$; Table~S12). The ratio data therefore do not support Eq.~\eqref{eq:intra} as the operative mechanism: the decline is dominated by additive noise or another concentration-dependent effect. The mean of $\ln R$ changed with concentration in 14 of 20 cells (12 positive) [Fig.~\ref{fig:ils}(b)]. In most laboratories, then, the ratio of two adenine bands changes with concentration. The model predicts such a drift when the band dispersion is correlated with site gain; a change of orientation or adsorption geometry with coverage produces the same effect, and these data cannot separate the two. The illustration of Sec.~\ref{sec:estimators} ($\Delta\propto\ln g$, $\sigma_\Delta=0.2$, both chosen, not measured) gives a rise of about 0.09 per unit of $\ln n$; the median observed slope, 0.08, is of the same size, which carries no inferential weight, and two cAg@785 cells reach 0.61 and 1.01, which such a dispersion does not produce.

In an exploratory analysis of an isotopic subset of serum data (uric acid and its isotopologue with and without human serum albumin),\cite{Gobbato2025} albumin raised the uric-acid band 3.7 to 5.4-fold and shifted and broadened it, which indicates an additional component in the same spectral window. With this overlap the subset cannot test competitive adsorption quantitatively, although it illustrates that a band attributed to one analyte can acquire contributions from another species, which the present model treats only as noise.

\subsection{What the data test}

Table~\ref{tab:ilsstatus} sorts the predictions by what these data can say about them. They are compatible with the bounds and signs that almost any mixture of additive and multiplicative noise would also produce, they cannot test the predictions that concern the tail or composition, and in two respects they disagree with the model. The public data therefore test some consequences of the model; they do not validate the gain law or its tail.

\begin{table*}
\caption{Predictions of the model and what the interlaboratory adenine data say about them.}
\label{tab:ilsstatus}
\begin{ruledtabular}
\begin{tabular}{lll}
\pc{0.34\textwidth}{Prediction} & \pc{0.16\textwidth}{Status} & \pc{0.42\textwidth}{Evidence and alternatives}\\
\hline
\pc{0.34\textwidth}{Taylor exponent $0\le\beta\le2$} & \pc{0.16\textwidth}{compatible} & \pc{0.42\textwidth}{72\% of point estimates; satisfied by almost any noise mixture, so not discriminating}\\
\pc{0.34\textwidth}{Larger $\beta$ for heteroscedastic methods} & \pc{0.16\textwidth}{compatible in sign} & \pc{0.42\textwidth}{difference 0.25; planned test inconclusive ($p=0.4$) and without power by design}\\
\pc{0.34\textwidth}{Rank-one fluctuations for one species} & \pc{0.16\textwidth}{compatible} & \pc{0.42\textwidth}{PC1 carries 94\% to 99\%; expected from the common factor $F$}\\
\pc{0.34\textwidth}{No $\beta>2$} & \pc{0.16\textwidth}{divergent in point estimates} & \pc{0.42\textwidth}{28\% of point estimates above 2, no single interval excludes 2; analyte-induced aggregation is an untested alternative}\\
\pc{0.34\textwidth}{$\Var(\ln R)$ slope between $-1$ and 0} & \pc{0.16\textwidth}{divergent} & \pc{0.42\textwidth}{median slope $-0.89$, $-1.36$ and $-1.11$ for three band measures; additive noise or another concentration-dependent effect}\\
\pc{0.34\textwidth}{Drift of mean $\ln R$ with concentration} & \pc{0.16\textwidth}{compatible, not specific} & \pc{0.42\textwidth}{14 of 20 cells; reorientation or a change of adsorption geometry gives the same sign}\\
\pc{0.34\textwidth}{Tail statistics: $\E[Q_n]$, thresholds in $\Nw$} & \pc{0.16\textwidth}{not testable} & \pc{0.42\textwidth}{one species, regime of common factors, no single-molecule calibration}\\
\pc{0.34\textwidth}{Compositional bias $R(G_c)$, estimator targets} & \pc{0.16\textwidth}{not testable} & \pc{0.42\textwidth}{one species; the serum isotopic subset has overlapping bands}\\
\end{tabular}
\end{ruledtabular}
\end{table*}

\section{Identifiability and a proposed test}
\label{sec:identifiability}

\subsection{What spectra identify}

Averaged spectra, such as those of the interlaboratory study, identify the variability mechanism ($\beta$) and the gain-weighted composition $\finf$, but not the gain law, $\hat s_w$, $\E[Q_n]$, the accessibility $G_c$ or the molecular composition. Four degeneracies limit what can be inferred. (i) With $\alpha$ free, estimates of $\alpha$ and $\ln\eta_c$ from single-molecule events are correlated (0.75 to 0.97 between replicates), and $\Gw$ is known only to a 10th to 90th percentile range of 0.43 to 2.38 times its true value with $10^4$ events and 0.72 to 1.46 with $10^5$; fixing $\alpha$ narrows this but turns an assumption into a result, which is acceptable only if the family is verified on the same substrate. The Fang family is preferred over a lognormal truncated at the threshold in 70\% to 79\% of replicates with 300 events and in all replicates from $10^4$ events on. (ii) The observed law is that of the product $g\omega$. For $\omega$ independent of $g$, $\Gw$ of the product is $\Gw(g)\E[\omega^2]/\E[\omega]$ (0.555 for isotropic $\cos^4\theta$, an illustrative choice); the factor appears in both the single-molecule calibration and the bulk tail term and cancels in $\Nw$, provided orientation statistics are the same in both regimes. The concentration dependence of the adenine band ratio (Sec.~\ref{sec:ils}) suggests that this condition can fail. (iii) Only the combination $(1+\CV_A^2)/\kappa$ enters spectra; separating $\kappa$ needs counting aggregates by microscopy. (iv) Band-dependent gain and chemistry are separable only with a second excitation wavelength or polarized measurements. For data, the identified object is the single-molecule intensity law above the detection threshold, not the gain law.

\subsection{A bounded observable}

\begin{figure}
\includegraphics[width=\columnwidth]{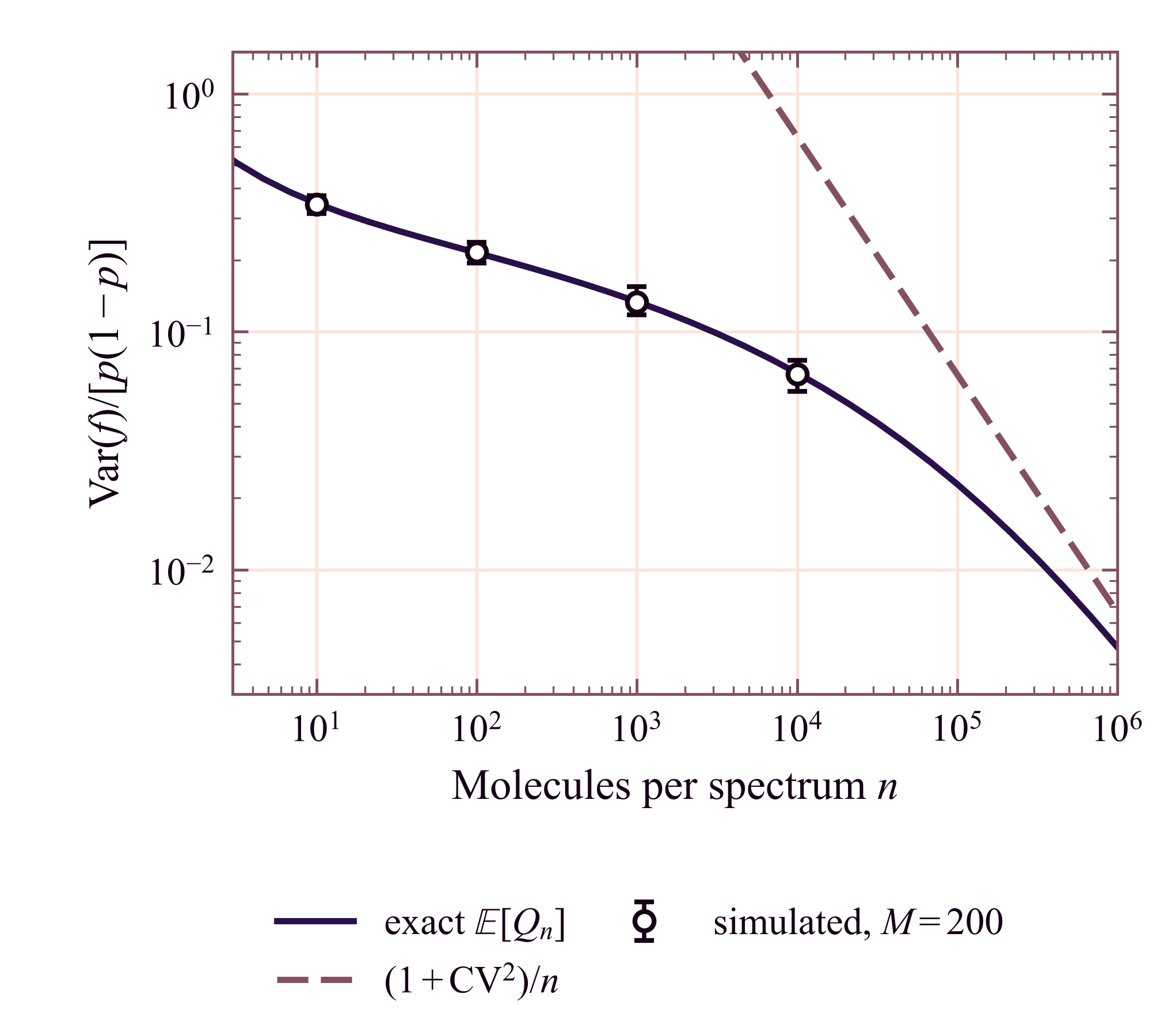}
\caption{Simulated isotopologue observable. Medians (points) and 10th to 90th percentiles (bars) of $\Var(f)/[p(1-p)]$ from $M=200$ spectra per level in an equimolar mixture with independent Fang weights (no aggregate level), compared with the exact $\E[Q_n]$ (solid) and the finite-variance approximation $(1+\CV^2)/n$ (dashed).}
\label{fig:bi}
\end{figure}

In a mixture of two isotopologues (same chemistry and accessibility, distinct bands), let $p$ be the mole fraction of B and $f$ the fraction of the signal of B in one spectrum. Let $w_i=A_{j(i)}g_i$ be the weight of molecule $i$, including its aggregate factor. Conditional on the weights, each molecule is B with probability $p$, so $\E[f\mid w]=p$ and $\Var(f\mid w)=p(1-p)\sum w_i^2/(\sum w_i)^2$. Hence
\begin{equation}
\Var(f)=p(1-p)\,\E[Q],\qquad Q=\frac{\sum_i w_i^2}{\left(\sum_i w_i\right)^2},
\label{eq:bianalyte}
\end{equation}
exactly, without linearization. The common factor $F$ cancels; the aggregate factors do not, because they multiply different subsets of molecules. When each aggregate holds few molecules, the weights are close to independent draws from the single-molecule intensity law (the law of $Ag$), and $\E[Q]$ is the $\E[Q_n]$ of that law, the quantity that a single-molecule calibration measures. When aggregates hold many molecules, molecules in one aggregate share $A_j$ and $\E[Q]$ exceeds that value; the size of the excess depends on $\kappa$ and $\CV_A$, which must then be measured separately (for example, $\kappa$ by microscopy). Because $0\le f\le1$, $\Var(f)$ is well estimated by a few hundred spectra, unlike the variance of intensities. In simulations with independent Fang weights (no aggregate level), the median of $\Var(f)/[p(1-p)]$ was within 2.5\% of the exact $\E[Q_n]$ for $M\ge50$ spectra per level, and the relative error was 6\% to 12\% with $M=200$ (Fig.~\ref{fig:bi}). Additive noise of 2\% changed the estimate by 3\% only at $n=10$. This precision suffices to distinguish the exact curve from the finite-variance approximation $(1+\CV^2)/n$, which exceeds it tenfold at $10^4$ molecules and exceeds 1 below that. These simulations did not include calibration uncertainty, overlapping bands or additive noise at high $\Nw$; Sec.~\ref{sec:identifiability}\,C adds them.

\subsection{Proposed experiment}

The prediction is fixed in advance once the single-molecule law, and where needed $\kappa$ and $\CV_A$, are measured independently. We propose four stages on one colloid or substrate batch, because a gain law does not transfer between substrates:\cite{Fang2008}
\begin{description}
\item[E1] Single-molecule calibration: $10^5$ events of an isotopologue pair confirmed by bianalyte statistics (with $10^4$ the test has little power against a truncated tail; see below), giving the intensity law, $\hat s_w$, $\eta_c$ and $\alpha$, and a test of the Fang family against the lognormal.
\item[E2] Convergence series: the equimolar mixture at 8 to 10 concentrations spanning about 0.1 to $10^4$ molecule equivalents per spectrum, 200 spectra per level (1000 at the extremes). The measured $\Var(f)/[p(1-p)]$ against $\Nw$ must fall on the $\E[Q]$ predicted from E1, with the uncertainty of E1 propagated into the predicted band. The rejection rule, for example a joint goodness-of-fit test over levels, should be fixed in advance together with its false-rejection rate and its power against named alternatives (correlated sites, a lognormal law, a truncated tail, an unmodeled aggregate level); the power against two of them is estimated below. The equality of the ratio of means and the mean of fractions in this pair is a negative control for the estimator bias.
\item[E3] Accuracy: the same Raman reporter free and bound to a protein or virus-like particle, at low and high coverage, testing $R(G_c)$ and the interpolation of the mean of fractions.
\item[E4] Digital: voxel counts at three thresholds, testing the curves $P(S>\tau\mid\mu)$ predicted from E1.
\end{description}
E1 and E2, with an aggregate count where aggregates hold many molecules, test the tail statistics of the weights through $\E[Q]$. They do not test the compositional bias: isotopologues share chemistry and accessibility, so in this pair the gain weighting cancels, and $R(G_c)$ is tested only by E3.

The design rests on conditions that can be checked before the series is recorded. (a) The pair must share accessibility. Isotopologues need not share affinity: in nanogaps, methyl viologen and its deuterated form had single-analyte dissociation constants of $20\pm5$ and $32\pm5~\mu$M.\cite{Grys2021} If the affinity ratio does not depend on gain, each molecule is B with the adsorbed probability $p'$ instead of $p$, Eq.~\eqref{eq:bianalyte} holds with $p'$, and $p'$ is estimated by the ratio of means; single-analyte isotherms of both species on the same batch check this. (b) Site coverage should stay below about 0.1, where competitive occupancy changes $\finf$ by less than 2\% (Sec.~\ref{sec:estimators}\,A). (c) Laser power and dwell time must stay below the damage threshold of the hottest sites, because photodegradation truncates exactly the tail that E2 tests. (d) The acquisition time must be compared with the residence time, which sets the renewal number $K$ of Sec.~\ref{sec:renewal}. (e) Aggregates per spectrum must be counted when aggregates hold many molecules. (f) The highest levels need a signal-to-noise ratio of order 100, and E1 about $10^5$ events (see below). The levels of E2 are set in $\Nw$, which requires $\hat s_w$ from E1 and the measured $C_{\mathrm{tot}}$; they are therefore prepared by dilution and assigned their $\Nw$ after E1.

We simulated E1 and E2 to estimate the power of the tail test (Table~S18). E1 fitted the Fang family with $\alpha$ fixed; E2 used 9 levels from $\Nw=0.1$ to $10^4$ with the numbers of spectra given above. Additive noise was set by the signal-to-noise ratio (SNR) of the mean spectrum of each level and inflated by $1/(1-\rho^2)$ when the reference spectra overlap. For bands shifted by 5 channels, $\rho=0.72$; the shift of the uric-acid isotopologue pair of Gobbato \textit{et al.}\ is about 5~cm$^{-1}$,\cite{Gobbato2025} so a pair of this kind requires fitting overlapping bands. The expected noise contribution was subtracted, and the 5\% threshold was calibrated on simulations under the Fang law with the uncertainty of E1 propagated. Against a lognormal law with the same $\Gw$ ($\sigma=2.5$), E2 rejects in all replicates, but E1 alone already does: the Fang fit runs to the boundary $A'\to\infty$ in every replicate. The Fang law truncated at the damage threshold is the harder case. E1 does not see the truncation (median fitted $A'$ of 118.8, against 120.3 without it), whereas in E2 the measured variance falls to 0.35 of the prediction at $\Nw=10^4$. With $10^4$ E1 events the power is only 0.36 without noise, because the uncertainty of $A'$ spreads the predicted curve by about 45\% (one standard deviation) at high $\Nw$. With $10^5$ events it is 1.00 without noise and 0.97 at SNR 100, but 0.20 at SNR 20 and 0.12 with overlapping bands: above $\Nw\approx10^3$ the noise variance of $f$, about $1/(2\,\mathrm{SNR}^2)$, exceeds $\E[Q]$. The tail test therefore needs about $10^5$ calibration events and an SNR of order 100 at the highest levels; with less, it detects a wrong law shape but not a truncated tail. These numbers assume independent sites (correlation divides the effective $\Nw$ by $\chi$, Sec.~\ref{sec:correlated}), no aggregate level and a noise variance known for each spectrum.

\section{Discussion}
\label{sec:discussion}

\subsection{What is new}

Table~\ref{tab:status} lists the main results by what they depend on and how they relate to earlier work. Several ingredients are known: the long tail of the enhancement distribution and the slow convergence of sums over molecules, the intensity-weighted mean $\langle F^2\rangle/\langle F\rangle$ (our $\Gw$) and the central-limit estimate of the number of molecules needed for a given precision,\cite{LeRu2006JCP} the compound Poisson moments and the Laplace representation of $\E[Q_n]$,\cite{Fuchs2002,McLeish1982} the ultraslow convergence of truncated power laws,\cite{Mantegna1994,Koponen1995} the fraction of one analyte per spectrum as a single-molecule diagnostic,\cite{LeRu2006JPCB,Etchegoin2007AC,Dieringer2007} and the isotopic internal standard.\cite{Zhang2005} That the mean targets a gain-weighted composition follows from linearity. The contribution of this work is what these ingredients imply for composition: the size of the bias in closed form for a measured gain law and its geometric reading, the targets of the estimators used in practice and the conditions under which calibration removes the bias, the exact crossover of the measured soft cutoff and its dependence on the law and on spatial correlation, and the exact variance of the bianalyte fraction, which turns a qualitative diagnostic into a quantitative test of the tail. Previous treatments of hot-spot statistics for quantification fitted truncated Pareto histograms of single-species maps without comparing estimators;\cite{Palla2015} a recent study used the change of single-band intensity histograms with concentration as a concentration fingerprint,\cite{Zhang2026} which is the single-species crossover of Sec.~\ref{sec:convergence} seen from the data; experimental digital studies did not compare the variances of the two estimators theoretically.\cite{Bi2024,Schorr2024} The comparison rests on targeted searches of PubMed, arXiv and general web search engines (last searched 26 December 2026) and on a full reading of the closest studies;\cite{LeRu2006JCP,LeRu2006JPCB,Etchegoin2007AC,Palla2015,Grys2021} it is not exhaustive.

\begin{table*}
\caption{Main results, the assumptions they depend on, and their relation to earlier work. "Any law" means any gain law with the moments that the result uses; "Fang" means the fitted AgFON law; "tail" means that the number rests mainly on the extrapolated part of that law above the damage threshold.}
\label{tab:status}
\begin{ruledtabular}
\begin{tabular}{lll}
\pc{0.40\textwidth}{Result} & \pc{0.16\textwidth}{Holds for} & \pc{0.36\textwidth}{Relation to earlier work}\\
\hline
\pc{0.40\textwidth}{Mean spectrum targets $\phi^G$; ratio of means consistent; calibration removes the bias only under the same joint law (Sec.~\ref{sec:estimators})} & \pc{0.16\textwidth}{any law} & \pc{0.36\textwidth}{target follows from linearity; conditions new}\\
\pc{0.40\textwidth}{$\Var(f)=p(1-p)\E[Q]$, Eq.~\eqref{eq:bianalyte}} & \pc{0.16\textwidth}{any law} & \pc{0.36\textwidth}{exact variance of the bianalyte fraction, new\cite{LeRu2006JPCB,Etchegoin2007AC}}\\
\pc{0.40\textwidth}{Two-level variance, aggregate floor and Taylor crossover, Eq.~\eqref{eq:cv2}} & \pc{0.16\textwidth}{any law} & \pc{0.36\textwidth}{compound Poisson identities applied in intensity units}\\
\pc{0.40\textwidth}{Precision needs $\Nw\ge1/\varepsilon^2$; $\Gw=\E[g^2]/\E[g]$} & \pc{0.16\textwidth}{any law} & \pc{0.36\textwidth}{reproduces Ref.~\onlinecite{LeRu2006JCP}, rewritten in $\Nw$}\\
\pc{0.40\textwidth}{Correlated sites replace $\Nw$ by $\Nw/\chi$} & \pc{0.16\textwidth}{any law; $\chi$ from the copula} & \pc{0.36\textwidth}{new}\\
\pc{0.40\textwidth}{Exact mean of fractions, normalization and mean-of-ratios biases} & \pc{0.16\textwidth}{any law; numbers Fang} & \pc{0.36\textwidth}{new; not compared in Ref.~\onlinecite{Palla2015}}\\
\pc{0.40\textwidth}{Logistic accessibility from gap geometry, $\nu=1.702/\sigma$} & \pc{0.16\textwidth}{gap model} & \pc{0.36\textwidth}{new; qualitative in Refs.~\onlinecite{Yang2024,Grys2021}}\\
\pc{0.40\textwidth}{Closed moments, $\eta_c=A'^4$, insensitivity of $\Gw$ to $\eta_{\min}$} & \pc{0.16\textwidth}{Fang family} & \pc{0.36\textwidth}{extends Ref.~\onlinecite{Fang2008}}\\
\pc{0.40\textwidth}{Soft-cutoff crossover 75 times later than a hard cutoff} & \pc{0.16\textwidth}{Fang, tail} & \pc{0.36\textwidth}{value new; slow convergence known\cite{Mantegna1994,Koponen1995}}\\
\pc{0.40\textwidth}{$R(10^8)=0.52$, apparent fraction 0.34} & \pc{0.16\textwidth}{Fang, little tail dependence} & \pc{0.36\textwidth}{new}\\
\pc{0.40\textwidth}{Thresholds $\psi=0.9$ at $\Nw=814$, skewness at $3.9\times10^5$} & \pc{0.16\textwidth}{Fang, tail} & \pc{0.36\textwidth}{new; 130 and $7.8\times10^3$ without the tail}\\
\pc{0.40\textwidth}{Digital against analog, $(1+\CV^2)p_{\mathrm{det}}$} & \pc{0.16\textwidth}{any law; numbers Fang} & \pc{0.36\textwidth}{new; experiments in Refs.~\onlinecite{Bi2024,Schorr2024}}\\
\pc{0.40\textwidth}{Power of the isotopologue test} & \pc{0.16\textwidth}{Fang, independent sites} & \pc{0.36\textwidth}{new}\\
\end{tabular}
\end{ruledtabular}
\end{table*}

\subsection{Practical consequences}

For quantification, the ratio of means, or equivalently the intensity-weighted mean of fractions, is the only estimator among those examined whose bias falls with the number of spectra; with an internal standard it should be applied as a ratio of summed intensities, not as an average of per-spectrum ratios. Normalizing each spectrum before averaging is a per-spectrum estimator whose target depends on the number of molecules per spectrum; a calibration built in one regime does not transfer to another. For the Fang law, any variance estimate taken from the spectra themselves, replicate or resampled, is typically too small up to at least $\Nw\approx10^4$; for another substrate the range has to be recomputed from its law. None of these choices corrects accuracy: the gain-weighted composition is the target of the best estimator, and only an internal standard with the same accessibility (an isotopologue) or a calibration at the same coverage and substrate region recovers the molecular composition (Sec.~\ref{sec:calibration}). Where sites are correlated the number of spectra needed grows by $\chi$, which a map of single-molecule intensities can estimate. A second principal component in spectra of one sample is expected from the fluctuation of the sampled composition and is not, by itself, evidence of heterogeneity. For large analytes such as proteins or viral particles, which are excluded from the narrowest gaps, the "true spectrum" assumed by unmixing models\cite{Liu2025} is a gain-weighted spectrum that changes with coverage.

\subsection{Limitations}

The numerical results rest on one substrate (AgFON) and one molecule, with an absolute calibration uncertain by $\pm44\%$; we present them as a calibrated example, and the identities and scaling laws as the results (Table~\ref{tab:status}). Quantities in absolute gain units ($\eta_c$, $\Gw$, $G_c$ and $p_{\mathrm{det}}$ for a stated $\tau$) scale with that calibration, and $R(10^8)$ moves within 0.48 to 0.58; quantities expressed in $n$ or $\Nw$ ($\E[Q_n]$, $\psi_n$, the thresholds in $\Nw$ and the estimator biases at given $n_w$) do not (Table~S13). Sites were treated as independent except in Sec.~\ref{sec:correlated}, where a Gaussian copula shows that correlation rescales $\Nw$ by $\chi$; that copula is a choice, not the field of a real gap, and the aggregate gain is assumed independent of site gains. Accessibility follows from a geometric model in which the spread of gains at fixed width and the distribution of gap widths are assumed; a value of $G_c$ for a given substrate and analyte requires an electromagnetic calculation of that system.\cite{Yang2024} Site renewal enters only through the minimal model of Sec.~\ref{sec:renewal}. Orientation, photodegradation, chemical enhancement and band-dependent gain enter only through $\omega$, $\rho$ and $h_c$. The digital analysis includes additive noise only in the Fisher-information comparison, and only to first order in occupancy. The public data reach only the regime of common factors: the tail predictions are untested, 28\% of the Taylor exponents exceed the upper bound of the model although no single interval excludes it, and the band-ratio variances decline faster than the model allows (Table~\ref{tab:ilsstatus}). The proposed isotopologue test inherits the aggregate level, which enters $\E[Q]$ when aggregates hold many molecules, and requires a pair of equal accessibility. Public virus SERS data\cite{Ye2022} could not be used because each deposited file is a single pixel, without blanks or dilutions.

\section{Conclusions}
\label{sec:conclusions}

Within the model and for any gain law, the following are demonstrated. The mean SERS spectrum converges, but to a gain-weighted composition set by the overlap between the sites each species can enter and the upper tail of the enhancement distribution. Among the estimators examined only the ratio of means reaches it, and per-spectrum normalization creates biases that more spectra do not remove. Calibration removes the bias only under the same joint law of gain, accessibility and coverage. The site-tail contribution to precision is controlled by $\Nw/\chi$, with $\chi\ge1$ for correlated sites.

For the measured AgFON law the following are computed. Its tail is controlled by $\eta_c=A'^4\approx2\times10^8$; the crossover to finite-variance behavior spans three and a half decades and is reached about 75 times later than with a hard cutoff at the damage threshold; and an analyte excluded above $10^8$ appears as about 34\% of an equimolar mixture. The thresholds attached to $\Nw$ rest largely on the extrapolated tail and must be recomputed for each substrate, whereas the compositional bias hardly depends on that tail.

The following remain untested. The public interlaboratory data are compatible with bounds that almost any noise model satisfies, cannot reach the tail or composition predictions, and disagree with the bound on band-ratio variances. The isotopologue experiment proposed here, with an independent single-molecule calibration, can confirm or refute the tail statistics; the compositional bias needs the accessibility contrast of its third stage.

\section*{Supplementary Material}
See the supplementary material for the per-cell exponents and confidence intervals of the interlaboratory analysis and its revised measures, the principal component analysis of those data and of simulated homogeneous mixtures, the analysis plan, the comparison of gain laws, the correlated-site calculation, the accessibility and gap-scaling calculations, the robustness of the ratio of means, the misspecification and Fisher-information calculations, the details of the digital comparison, the dependence of results on the absolute calibration, a table of numerical checks, and a description of the code that reproduces every number and figure.

\begin{acknowledgments}
The author acknowledges the Federal University of Maranh\~ao (UFMA) and the Coordination for the Improvement of Higher Education Personnel (CAPES), Brazil, Finance Code 001. Claude (Anthropic) was used to support the review of Python scripts, verification of numerical calculations, and revision of the manuscript's English and scientific text.
\end{acknowledgments}

\section*{Author Declarations}
\subsection*{Conflict of Interest}
The author has no conflicts to disclose. 

\subsection*{Author Contributions}
\textbf{Joel F\'elix Silva Diniz Filho:} Conceptualization (lead); Formal analysis (lead); Methodology (lead); Software (lead); Visualization (lead); Writing -- original draft (lead); Writing -- review \& editing (lead).

\section*{Data Availability}
The interlaboratory data for adenine are publicly available on Zenodo at \url{https://doi.org/10.5281/zenodo.3572359}, Ref.~\onlinecite{ILSdata}. The serum isotopic data are publicly available on Zenodo at \url{https://doi.org/10.5281/zenodo.17374939}. The code used to generate all the values and figures is available on Zenodo at \url{https://doi.org/10.5281/zenodo.25668247}.

\appendix

\section{Proof of Eq.~(\ref{eq:cv2})}
\label{app:prop1}

Let aggregate $j$ hold a Poisson($\lambda$) number of molecules with independent gains, so that $T_j=\sum_s g_{js}$ has $\E[T]=\lambda\E[g]$ and $\E[T^2]=\lambda\E[g^2]+\lambda^2\E[g]^2$. For $S=\sum_{j=1}^{K}A_jT_j$ with $K\sim\mathrm{Poisson}(\kappa)$ and $A$ independent of $T$, the compound Poisson identities give $\E[S]=\kappa\E[A]\E[T]$ and $\Var(S)=\kappa\E[A^2]\E[T^2]$. With $\E[A]=1$ and $I=\kappa\lambda\E[g]$,
\begin{align*}
\frac{\Var(S)}{I^2}&=\frac{(1+\CV_A^2)\left(\lambda\E[g^2]+\lambda^2\E[g]^2\right)}{\kappa\lambda^2\E[g]^2}\\
&=\frac{1+\CV_A^2}{\kappa}+\frac{(1+\CV_A^2)\,\Gw}{I}.
\end{align*}
For $A$ independent of $g$, $(1+\CV_A^2)\Gw=\E[A^2g^2]/\E[Ag]=G^{\mathrm{tot}}_w$, which gives Eq.~\eqref{eq:cv2}. When a single-molecule law measured over the whole substrate already samples the product $Ag$, $G^{\mathrm{tot}}_w$ is the intensity-weighted mean of that law and $\CV_A$ enters only through the floor. For the ratio of two species sharing aggregates, $\mathrm{Cov}(S_A,S_B)=\kappa\E[A^2]\E[T_A]\E[T_B]$, and the delta method for $\ln(\bar S_B/\bar S_A)$ cancels the floor, leaving Eq.~\eqref{eq:ratio}.

\section{Numerical methods}
\label{app:numerics}

The original calculations used Python 3.10 with NumPy 2.2.6 and fixed seeds; those added in revision used Python 3.13 with NumPy 2.5.3 and SciPy 1.18.1 (band-area fits) and a C program for the Monte Carlo of $\E[Q_n]$, in which $y=\eta^{1/4}/A'$ was drawn exactly from $y^{-4}e^{-y}$ by rejection from a Pareto proposal. For site renewal, $\E[Q_n]$ used $\phi_h''(t)=\frac{K-1}{K}\phi_g^{K-2}\phi_g'^2+\frac1K\phi_g^{K-1}\phi_g''$ at argument $t/K$. The Fisher information used the first-order density $f(s\mid\mu)=(1-\mu)\mathcal N(s)+\mu\,(p_g*\mathcal N)(s)$, convolved by FFT on a grid of $4\times10^4$ points up to $20\tau$, with the tail above that grid added analytically. Thresholds in $\Nw$ were interpolated on 40 points per decade of $n$. Lemma 1 was checked against direct quadrature to seven digits. $\E[Q_n]$ and $\E[f]$ were computed by trapezoidal quadrature on logarithmic grids; for $\E[Q_n]$ the grids had 1500 points in $t$ from $10^{-14}$ to $10^{4}$ (with gains scaled to unit mean) and $10^{5}$ points in $\eta$ up to $10^{16}$. Competitive occupancy was simulated with $m$ sites per spectrum, each occupied by A, B or neither according to Eq.~\eqref{eq:occupancy} with abrupt exclusion of B above $G_c=10^8$, at low ($Kx=0.05$) and high ($Kx=5$) coverage. Digital curves $P(S>\tau\mid\mu)$ were simulated on a grid of 0.1 decade in $\mu$, the derivative of $\mathrm{logit}\,P$ was obtained by local quadratic fits, and points were retained only with at least 10 positive and 10 negative voxels among $10^3$. Maximum-likelihood fits to single-molecule events used the truncated family above $\tau$ with one free parameter ($\eta_c$) or two ($\eta_c$, $\alpha$), on events simulated from the Fang law itself, so the family comparison of Sec.~\ref{sec:identifiability} measures identifiability, not goodness of fit to data. $A'$ was fitted by least squares on the logarithms of the 14 tabulated percentages. Other settings: principal components of a homogeneous mixture, references of three Gaussian bands shifted to a set cosine, base case of two species, 50 bands, 1\% noise, $10^3$ spectra, $10^3$ molecules per spectrum and $\kappa=20$ with $\CV_A=1$, varied one factor at a time with 40 replicate data sets (Table~S23); concentration series, $\kappa=20$, $\sigma_A=0.5$ (lognormal $A$), 20 to 2000 molecules per aggregate, 600 spectra per level; ratio check of Eq.~\eqref{eq:ratio}, $\kappa=20$, $\sigma_A=1$, 50 molecules of A and 25 of B per aggregate, 500 replicates of 20 spectra; competitive occupancy, $m=10^2$ and $10^4$ sites per spectrum; estimator comparison, 400 replicates; correlated sites, periodic square lattices of $64^2$ to $512^2$ sites with one molecule per site, gains $F^{-1}[\Phi(z)]$ from a Gaussian field $z$ generated by circulant embedding, 800 to 4000 replicates, and $\rho_g(\rho_z)$ by two-dimensional quadrature on a grid of 5401 points in $z$, checked against a grid of 3401 points; robustness of the ratio of means, $10^3$ molecules of A per spectrum, 500 spectra, 100 replicates. Every Monte Carlo calculation and its exact counterpart are compared in Table~S24. Seeds and scripts are in the code repository. The use of an AI tool in this work is described in the Acknowledgments.

\bibliography{references}

\end{document}